# Tungsten-based bulk metallic glasses

Limin Lai[1]†, Shengbiao Zhang[2]†, Chenyang Li[3]†, Carter Francis[4], Jian Liu[5], Joerg C. Neuefeind[6], Ke An[6], Paul M. Voyles[4], Wei Chen[3*], Shengfeng Guo[1*], Wen Chen[2,5,7*]

[1] School of Materials and Energy, Southwest University, Chongqing, China

[2] Department of Mechanical and Industrial Engineering, University of Massachusetts, Amherst, MA, USA

[3] Department of Materials Design and Innovation, University at Buffalo, The State University of New York, Buffalo, NY, USA

[4] Department of Materials Science and Engineering, University of Wisconsin, Madison, Madison, WI, USA

[5] Department of Aerospace and Mechanical Engineering, University of Southern California, Los Angeles, CA, USA

[6] Neutron Scattering Division, Oak Ridge National Laboratory, Oak Ridge, TN, USA

[7] Mork Family Department of Chemical Engineering and Materials Science, University of Southern California, Los Angeles, CA, USA

† These authors contributed equally to this work.

* Corresponding authors: wchen226@buffalo.edu (Wei Chen); sfguo@swu.edu.cn (Shengfeng Guo); wchen001@usc.edu (Wen Chen)

## Abstract

Bulk metallic glasses span diverse alloy families, but alloys based on tungsten (W)—the metal with the highest melting temperature—have remained a conspicuous exception because of their poor glass-forming ability. Here we report the first family of W-based bulk metallic glasses, discovered through an *a priori* alloy-design strategy guided by an icosahedral-rich Frank-Kasper phase. The resulting W-Co-Ta-B glasses combine record-breaking glass transition temperatures approaching 1,200 K with high stiffness, hardness, and exceptional wear resistance up to 1,073 K. Electron nanodiffraction, neutron diffraction, and *ab initio* molecular dynamics reveal pronounced five-fold order and diverse distorted motifs. Geometric frustration, efficient atomic packing, and diverse local environments increase the topological and chemical complexity of crystallization, establishing Frank–Kasper phases as structural and compositional prototypes for discovering new glass-forming alloys.

## Introduction

Structural materials for extreme environments must retain mechanical integrity and resistance to degradation at elevated temperatures, yet maintaining robust mechanical performance over a broad temperature range remains challenging. Bulk metallic glasses (BMGs) offer an unusual route to this materials space because their non-periodic atomic structures give rise to exceptional elastic resilience, strength, and wear resistance (*1, 2*). However, their thermodynamically metastable nature makes them susceptible to structural relaxation and crystallization upon heating (*3*). Above the glass transition temperature ($T_g$), BMGs soften rapidly in the supercooled-liquid regime, limiting their use in structural applications at elevated temperatures. Increasing $T_g$ and suppressing crystallization are therefore central to extending BMGs toward high-temperature applications.

$T_g$ generally increases with the melting temperatures of its constituent elements (*4*), motivating the development of refractory BMGs with high thermal stability (*5-8*). Tungsten (W), the metal with the highest melting temperature, is particularly attractive, yet W-based alloys have historically exhibited extremely poor glass-forming ability (GFA). Since the seminal work in the late 1970s (*9, 10*), several W-based systems have been vitrified (*11, 12*), but they require cooling rates above $10^6$ K/s and are typically restricted to ribbons or films thinner than 100 μm. Millimeter-scale W-based BMGs have therefore remained elusive in the history of BMG alloy development (**fig. S1**).

Despite the importance of GFA, its physical origin remains incompletely understood, and the *a priori* prediction of BMG-forming compositions remains challenging. Thermodynamic and kinetic descriptors—including the reduced glass transition temperature, supercooled-liquid region, and liquid fragility—have substantially advanced comparison of known glass-forming alloys (*13-15*), but generally require properties measured only after an amorphous alloy has been produced. Empirical criteria based on atomic-size mismatch and heats of mixing provide accessible compositional guidance but limited predictive precision (*16*). Consequently, discovery of new BMGs still relies heavily on trial-and-error experimentation, although high-throughput screening and data-driven approaches increasingly accelerate screening (*5, 17, 18*).

Here we report an *a priori* alloy-design strategy guided by a Frank-Kasper intermetallic phase, leading to the first family of W-based BMGs, W-Co-Ta-B. These alloys exhibit a record-high $T_g$ approaching 1200 K together with exceptional thermomechanical performance, including high-temperature hardness and wear resistance up to 1073 K. Neutron diffraction, *ab initio* molecular dynamics simulations, and electron nanodiffraction reveal pronounced five-fold order and diverse distorted motifs, providing a structural basis for their enhanced GFA. More broadly, our results establish Frank-Kasper-phase-guided alloy design as a route for discovering new BMG-forming systems.

## Alloy Design and Characterization

The search for W-based BMGs began with the W-Co binary system, in which W and Co form the $\mu$-$Co_7W_6$ Frank-Kasper phase (space group $R\bar{3}m$) (*19*). Frank-Kasper phases, also known as topologically close-packed (TCP) phases, are a class of intermetallic compounds built from densely packed polytetrahedral units. A key structural feature of these phases is abundant icosahedral short-range order, whose characteristic five-fold symmetry closely resembles that found in supercooled liquids and metallic glasses (*20*). Icosahedral ordering has long been recognized as favorable for glass formation because it combines efficient local packing with rotational symmetry incompatible with long-range translational periodicity, thereby frustrating crystallization (*21-27*). Previous studies have shown that the short-range order in metallic glasses often resembles that of corresponding crystalline phases, while supercooled liquids can develop medium-range ordered clusters analogous to crystalline structural motifs (*28*). Motivated by this connection, we adopted an inverse alloy design strategy using the $\mu$-$Co_7W_6$ Frank-Kasper phase as the structural prototype for W-based BMG development.

Following empirical GFA guidelines (*16*), B was introduced as a key alloying element because of its deep eutectic interaction with W at $W_{73}B_{27}$ (at. %), large atomic-size mismatch relative to W and Co (>12%), and negative heats of mixing with W (-31 kJ/mol) and Co (-24 kJ/mol) (*29*). B also promotes covalent metal-metalloid bonding, which is favorable for increasing $T_g$ (*23*). To improve processability during arc melting, 5 at.% Ta was introduced by partially substituting for W. This substitution lowers the melting temperature while maintaining strong chemical interactions, as reflected by the negative heats of mixing of Ta with W (-7 kJ/mol), Co (-24 kJ/mol), and B (-54 kJ/mol) (*29*).

These considerations led directly to $W_{34.5}Co_{46}Ta_5B_{14.5}$, located at the intersection of the $\mu$-$Co_7W_6$ Frank-Kasper composition line and the $W_{73}B_{27}$ eutectic line in the pseudo-ternary W(Ta)-Co-B composition diagram (**Fig. 1A**). To increase $T_g$, the search was extended toward higher W contents along the $W_{73}B_{27}$ eutectic trajectory, yielding $W_{34.5}Co_{46}Ta_5B_{14.5}$, $W_{38}Co_{41}Ta_5B_{16}$, $W_{40}Co_{37}Ta_5B_{18}$, $W_{42}Co_{35}Ta_5B_{18}$, $W_{44}Co_{33}Ta_5B_{18}$, and $W_{46}Co_{31}Ta_5B_{18}$, hereafter designated W34.5, W38, W40, W42, W44, and W46, respectively (**Fig. 1A**). Fully amorphous rods were fabricated by copper-mold suction casting **(Fig. 1B**). X-ray and neutron diffraction show the diffuse scattering characteristic of metallic glasses (**Fig. 1C** and **fig. S2**). The critical casting diameter ($d_c$) ranges from 1 mm to 2 mm with W38 exhibiting the highest GFA ($d_c$ = 2 mm). Its estimated critical cooling rate of $10^2$~$10^3$ K/s is compatible with laser-based processing such as welding and additive manufacturing, which typically involve cooling rates of $10^3$~$10^6$ K/s (*30*).

The thermal stability of the W-Co-Ta-B BMGs is summarized in **Fig. 1D**. $T_g$ rises from 1077 K for W34.5 to 1197 K for W46 as the W content increases. The crystallization onset temperature ($T_x$) increases from 1123 K to 1256 K, resulting in supercooled-liquid regions (i.e., $\Delta T_x = T_x - T_g$) of approximately 45-60 K. These values are more than twice those reported for conventional W-based metallic-glass ribbons (*11, 12*), and are comparable to those of several well-established BMG systems, including Zr- and Pd-based alloys (*5*). All compositions exhibit multiple crystallization events over a broad temperature range, indicating multi-stage crystallization pathways involving competing crystalline phases. Together with the appreciable supercooled-liquid regions, this crystallization complexity may promote glass formation by increasing the kinetic barriers to crystallization (*31*). The W-Co-Ta-B alloys also exhibit near-eutectic melting, with narrow liquidus ($T_l$)-solidus ($T_m$) intervals of ~30–50 K (**Fig. 1E**).

To further evaluate the design strategy, two additional W-rich alloys with higher W contents, $W_{48}Co_{29}Ta_5B_{18}$ and $W_{59}Co_{12}Ta_5B_{24}$, were investigated (hollow symbols in **Fig. 1A**). Although both compositions lie along the W-B eutectic line, they are farther from the $\mu$-$Co_7W_6$ composition line and neither could be vitrified into a fully amorphous rod. Thus, the deep-eutectic criterion alone is insufficient to identify BMG-forming compositions. Instead, the W-Co-Ta-B results highlight the value of combining eutectic-based selection with guidance from the icosahedral-rich $\mu$-$Co_7W_6$ Frank-Kasper phase for the *a priori* discovery of BMG-forming compositions.

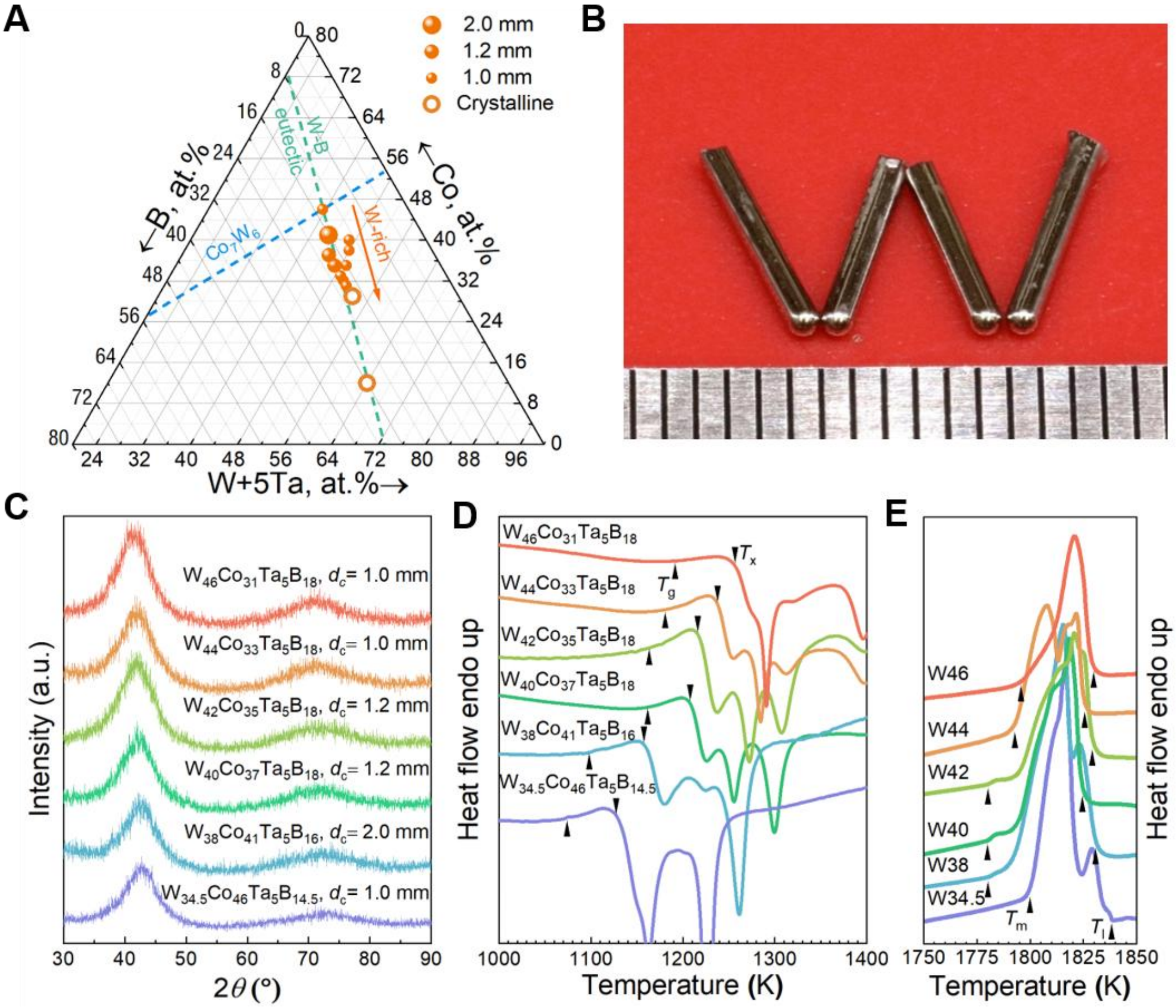

**Fig. 1 Design and characterization of W-Co-Ta-B BMGs**. (**A**) Pseudo-ternary composition diagram illustrating the alloy design strategy and compositions of the developed W-Co-Ta-B BMGs. (**B**) Representative images of as-cast W-Co-Ta-B BMG rods. (**C**) X-ray diffraction patterns of as-cast rods with different diameters ($d_c$), confirming their fully amorphous structures. **(D**) Differential scanning calorimetry (DSC) curves showing the glass transition temperature ($T_g$) and crystallization onset temperature ($T_x$) of the W-Co-Ta-B BMGs. The upward and downward arrows indicate $T_g$ and $T_x$, respectively. (**E**) DSC melting curves showing the solidus temperature ($T_m$) and liquidus temperature ($T_l$) of the W-Co-Ta-B BMGs. The left and right upward arrows indicate $T_m$ and $T_l$, respectively.

## Thermomechanical Properties

The W-Co-Ta-B BMGs exhibit exceptional thermomechanical performance. As shown in **Fig. 2A**, they combine record-breaking $T_g$ approaching 1200 K with Young’s modulus ($E$) of ~320 GPa, exceeding values reported for many BMGs, including refractory systems based on Ir (*5*), Mo (*6*), and Re (*8*). The alloys also exhibit ultrahigh compressive strengths approaching 5.5 GPa (**fig. S3**). Across diverse BMG families, $E$ increases approximately linearly with $T_g$ (**Fig. 2A** and **table S1**), in accordance with the common influence of interatomic bonding on resistance to elastic deformation and the thermal activation required for structural relaxation (*32, 33*).

Consistent with their high stiffness and strength, the W-Co-Ta-B BMGs also exhibit exceptional hardness and wear resistance. At room temperature, the representative W44 BMG exhibits a Vickers hardness ($H_V$) of 16.3 GPa and a wear resistance ($R_W$) of $3.21 \times 10^{15}$ Pa (**Fig.**

**2B** and **table S2**), exceeding values reported for many BMGs and other high-performance engineering materials, including Ni-based superalloys and refractory alloys (*34-37*). Raw-material cost analysis further shows that the W-Co-Ta-B alloys are orders-of-magnitude less expensive than Ir- and Re-based BMGs while remaining comparable to Fe-, Ni-, and Mo-based systems (**Fig. 2C** and **table S3**).

The ultrahigh $T_g$ of the W-Co-Ta-B BMGs further suggests exceptional thermal stability. To evaluate their high-temperature behavior, W44 was selected as a representative composition; its hardness was characterized from room temperature to 1173 K and its wear resistance to 1073 K (Methods). Its hardness retains a value as high as 12.3 GPa at temperatures up to 1173 K (**Fig. 2D**), substantially above other advanced materials—including Fe-based BMGs, superalloys, Tribaloy T-800, and refractory alloys (*38-42*). Its wear resistance remains high from room temperature to 1073 K, decreasing from $3.21 \times 10^{15}$ Pa to $1.13 \times 10^{14}$ Pa (**Fig. 2E**) while remaining competitive with state-of-the-art wear-resistant materials, such as GCr15 bearing steel, Ti-Al-Cr-Nb intermetallics, $AlCoCrFeNi_{2.1}$ eutectic high-entropy alloy (HEA), WMoNbTa refractory alloy, Ir-based BMGs, and SiC-WC composites (*43, 44*). Detailed temperature-dependent comparisons are provided in **tables S4** and **S5**, respectively. As discussed below, the remarkable thermomechanical properties are associated with strong interatomic bonding and diverse icosahedral-like motifs in the W-Co-Ta-B glassy structure.

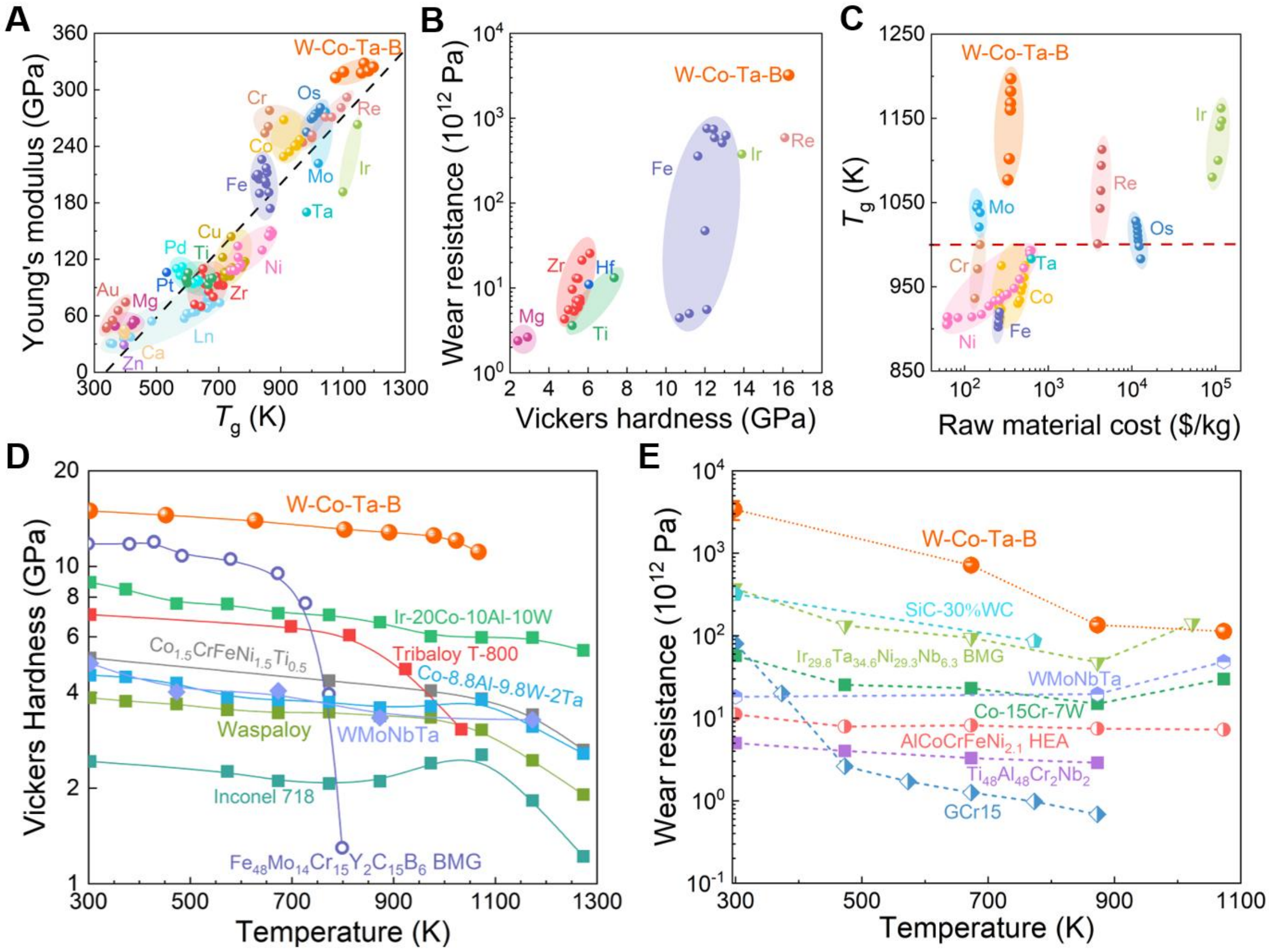

**Fig. 2 Thermomechanical properties of W-Co-Ta-B BMGs compared with other BMGs and representative crystalline alloys.** (**A**) Young’s modulus versus $T_g$ for the W-Co-Ta-B BMGs developed in this study and representative BMGs reported in the literature. **(B)** Comparison of wear resistance and Vickers hardness between the $W_{44}Co_{33}Ta_5B_{18}$ BMG and previously reported BMGs. **(C)** $T_g$ versus raw-material cost for the W-Co-Ta-B BMGs and other representative BMGs reported in the literature. **(D)** Temperature dependence of Vickers

hardness for the $W_{44}Co_{33}Ta_5B_{18}$ BMG compared with representative high-temperature structural alloys reported in the literature. (**E**) Temperature dependence of wear resistance for the $W_{44}Co_{33}Ta_5B_{18}$ BMG compared with state-of-the-art wear-resistant alloys reported in the literature. Literature data for panels A-E are summarized in **tables S1-S5**.

## Structural Characterization and Modeling

The Frank-Kasper-phase-guided design strategy is based on the premise that icosahedral-rich motifs associated with the parent phase are reflected in the amorphous structure and contribute to glass formation. To examine this connection, we analyzed rotational symmetries in electron nanodiffraction patterns from two representative alloys of W44 and W38. Coherent nanodiffraction is sensitive to local and medium-range structural correlations at a length scale set by the diameter of the probe beam (0.5 nm in this case). Rotational symmetries in nanodiffraction reflect local symmetries in the atomic structure that are not detectable by conventional large-area diffraction techniques (*45, 46*). Example diffraction patterns exhibiting dominant two-fold and ten-fold symmetries are shown in **Fig. 3A and 3B**, respectively. To systematically extract local symmetry information representative of the whole sample, we employed the angular symmetry coefficients (*46*) . The symmetry coefficient ($S_n$) is defined as the average angular autocorrelation at the characteristic angles associated with a given $n$-fold rotational symmetry (Methods). Compared with angular power-spectrum analysis, this approach minimizes artefacts arising from Fourier transformation and Friedel-symmetry breakdown, thereby providing a more direct measure of local structural symmetry.

Average symmetry coefficients from many thousands of diffraction patterns for W44 and W38 BMGs are shown as a function of scattering vector in **Fig. 3C**. Both alloys exhibit strong ten-fold symmetry centered at 3.7 and 3.5 $nm^{-1}$ for W44 and W38, respectively. Because ten-fold diffraction symmetry reflects motifs with strong five-fold rotational order, these results provide direct evidence for abundant icosahedral or icosahedral-like ordering. The shift of the ten-fold-symmetry peak toward lower $k$ values in W38 suggests a larger characteristic spacing associated with these motifs, whereas its substantially stronger ten-fold signal indicates a higher population of icosahedral-like structures. The W38 ten-fold symmetry is especially strong compared not just to W44 but also to previously studied Zr- and Pd-based BMGs (*45-47*). Both W alloys exhibit a distinct two-fold-symmetry peak at lower $k$ (2.6 or 2.8 $nm^{-1}$, respectively). Two-fold symmetry can arise from any ordered motif, including icosahedra. By contrast, crystallographically allowed symmetries such as four-fold and six-fold order are weak, indicating that simple crystal-like motifs constitute only a minor fraction of the amorphous structure. Collectively, these observations demonstrate that five-fold-symmetric motifs dominate the local ordering in the W-based BMGs, consistent with the structural characteristics of the Frank–Kasper prototype.

*Ab initio* molecular dynamics (AIMD) simulations combined with Voronoi tessellation analysis further resolve local atomic packing in W44 BMG (Methods). These simulations resolve the atomistic configurations underlying the experimental diffraction signatures by translating the observed five-fold symmetry into quantifiable local polyhedra and chemically resolved packing motifs. The simulated radial distribution function agrees closely with neutron-diffraction measurements (**Fig. 3D**, inset), supporting the atomistic model. More than 60% of local environments are classified as icosahedral-like, whereas crystal-like motifs constitute only a minor fraction (**Fig. 3D**). This fraction of icosahedral-like polyhedra exceeds those reported for many robust glass-forming systems, such as those based on Zr (*45, 48*) and Pd (*49*). For example, the Zr-based Vit 1 BMG contains ~23% icosahedral-like Voronoi polyhedra (*48*). The predominance of icosahedral-like motifs in W44 is consistent with the electron nanodiffraction results and indicates a densely packed atomic network characterized by high coordination numbers and efficient local packing. Notably, many of the observed polyhedra, such as <2 8 0> and <2 8 1>, are distorted rather than ideal icosahedra and contain partial crystal-like character. These hybrid motifs combine five-fold local order with limited translational compatibility, facilitating dense packing while retaining the geometric frustration (*27*). Because ideal icosahedra cannot tile three-dimensional space, the incorporation of partial crystal-like character provides a structural pathway for dense packing without establishing long-range periodicity.

The local atomic environments are also chemically diverse in W44. High-coordination icosahedral-like motifs are predominantly W-centered, including <0 12 2>, <0 12 3>, and <0 12 4>, whereas frequent B-centered motifs include the <3 6 0> tricapped trigonal prism (TTP) and <2 8 0> Archimedean antiprism (**Fig. 3D**). Coexistence of W- and Co-centered icosahedral-like motifs with B-centered prismatic units accommodates both the dense-packing preference of the metallic constituents and the charge-saturation tendency of the metalloid B (*26*). Importantly, the glass contains a broad distribution of Voronoi-polyhedron types rather than being dominated by a single motif, indicating substantial topological diversity. This complementary packing of chemically distinct motifs is consistent with established efficient cluster-packing and cluster-plus-glue-atom models of metallic glasses (*50, 51*). Together, pronounced fivefold order, distorted local packing, and chemical diversity provide a structural basis for enhanced resistance to crystallization.

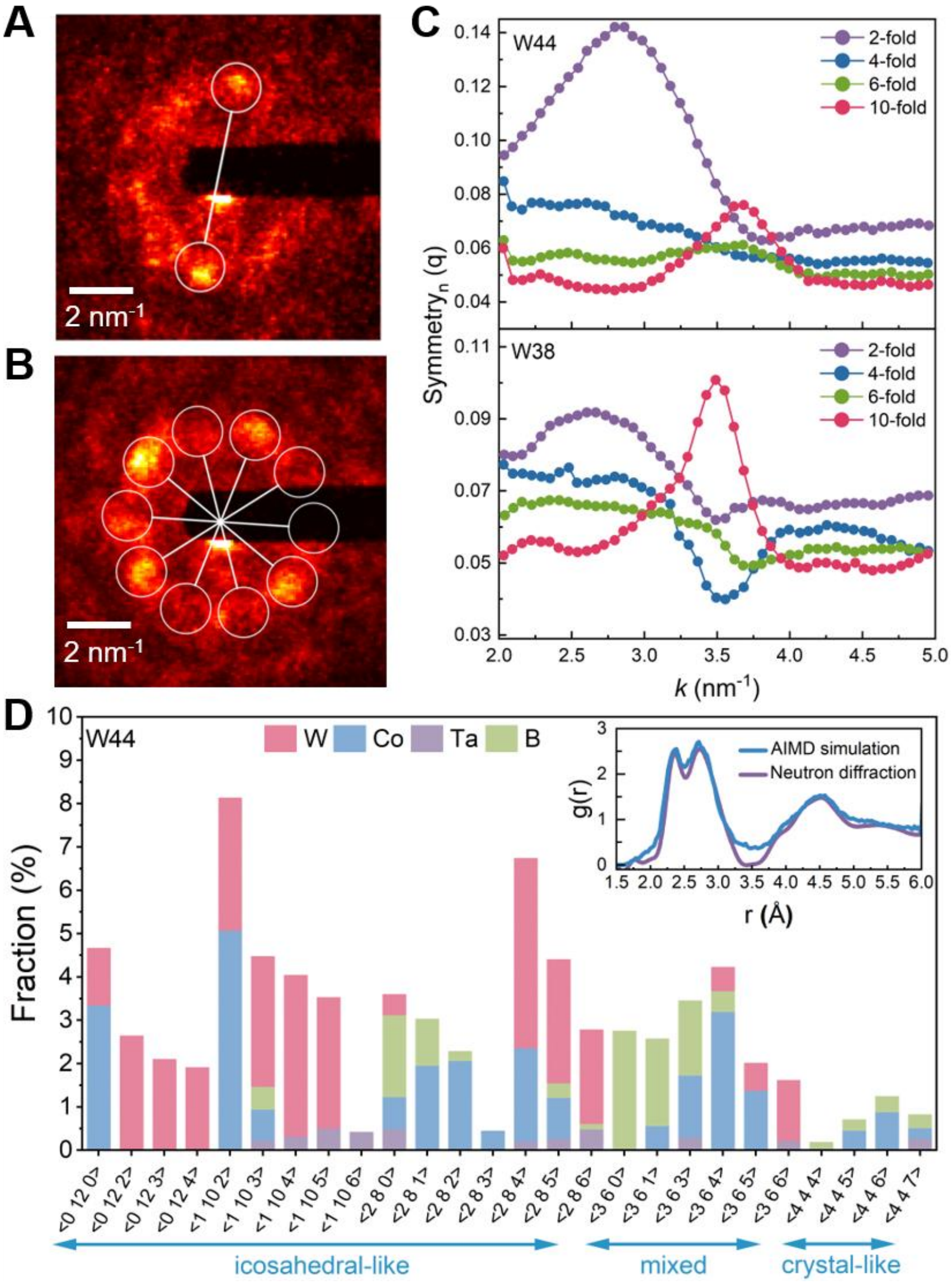

**Fig. 3 Atomic-scale structural analysis of W-based BMGs.** (**A**) Example electron nanodiffraction pattern from $W_{44}Co_{33}Ta_5B_{18}$ exhibiting two-fold symmetry. (**B**) Example electron nanodiffraction pattern from $W_{44}Co_{33}Ta_5B_{18}$ exhibiting pronounced ten-fold symmetry, indicative of an icosahedral-like structural motif. (**C**) Symmetry coefficients ($S_n$) as a function of scattering vector magnitude ($k$) for two-fold, four-fold, six-fold, and ten-fold rotational symmetries in $W_{44}Co_{33}Ta_5B_{18}$ (W44) and $W_{38}Co_{41}Ta_5B_{16}$ (W38) BMGs. (**D**) Distribution of the major Voronoi polyhedra (VP) indices in *ab initio* molecular dynamics (AIMD) simulation of the $W_{44}Co_{33}Ta_5B_{18}$ BMG. The bottom axis is sorted by VP type. Inset: comparison of the radial distribution function $g(r)$ obtained from neutron diffraction and simulations, demonstrating good agreement.

## Discussion

In this study, we developed a new family of W-based BMGs inspired by a Frank-Kasper intermetallic phase. We next examine the physical origin of this enhanced GFA. Among the many thermodynamic and kinetic parameters proposed to describe glass formation, the reduced glass transition temperature, $T_{rg} = T_g/T_l$, remains one of the most widely used empirical indicators (*13*). According to Turnbull’s criterion (*13*), higher $T_{\mathrm{rg}}$ generally favors vitrification by narrowing the temperature interval between the liquidus and glass transition. For the W-Co-Ta-B BMGs, $T_{\mathrm{rg}}$ increases from ~0.58 to ~0.66 as W increases from 34.5 to 46 at.% (**Fig. 4**, **A** and **B**), mainly because $T_{\mathrm{g}}$ rises strongly while $T_{\mathrm{l}}$ varies much less. The resulting $T_{\mathrm{rg}}$ values are comparable to those of robust glass-forming alloy systems such as Pd-, Co-, and Zr-based BMGs (**fig. S4**), yet $T_{\mathrm{rg}}$ does not correlate directly with the experimentally measured GFA, quantified by $d_{\mathrm{c}}$ (**Fig. 4A**).

A similar conclusion emerges from the excess Gibbs free energy ($\Delta G$) between the liquid and crystalline states (Methods and **fig. S5**). Because a smaller $\Delta G$ corresponds to a lower thermodynamic driving force for crystallization, it is generally expected to favor glass formation (*13*). Nevertheless, no clear correlation between $\Delta G$ and $d_{\mathrm{c}}$ is observed for the W-Co-Ta-B BMGs (**Fig. 4**, **A** and **C**).

From a kinetic perspective, high GFA is frequently associated with strong-liquid behavior (*15, 52, 53*). According to Angell’s fragility concept, strong liquids with low fragility ($m$) retain comparatively high viscosities in the supercooled-liquid regime, slowing crystallization and facilitating vitrification (*54*). Yet the W-Co-Ta-B BMGs likewise show no simple correlation between $m$ and GFA (**Fig. 4C**). These observations indicate that neither conventional thermodynamic nor kinetic descriptors alone can adequately explain the variation in GFA within the W-based BMG system.

Previous studies have proposed that glass formation should be considered through the combined effects of $T_{\mathrm{rg}}$ and fragility (*55*). By combining these two parameters in a regression model, Johnson and co-workers established a quantitative relationship between GFA and the coupled thermodynamic-kinetic response of metallic liquids (*55*). Applying this model to the present W-Co-Ta-B alloys yields a predicted $d_{\mathrm{c}} \approx 84$ mm, far above the experimentally measured values. Thus, conventional thermodynamic and kinetic descriptors do not adequately explain the variation in GFA.

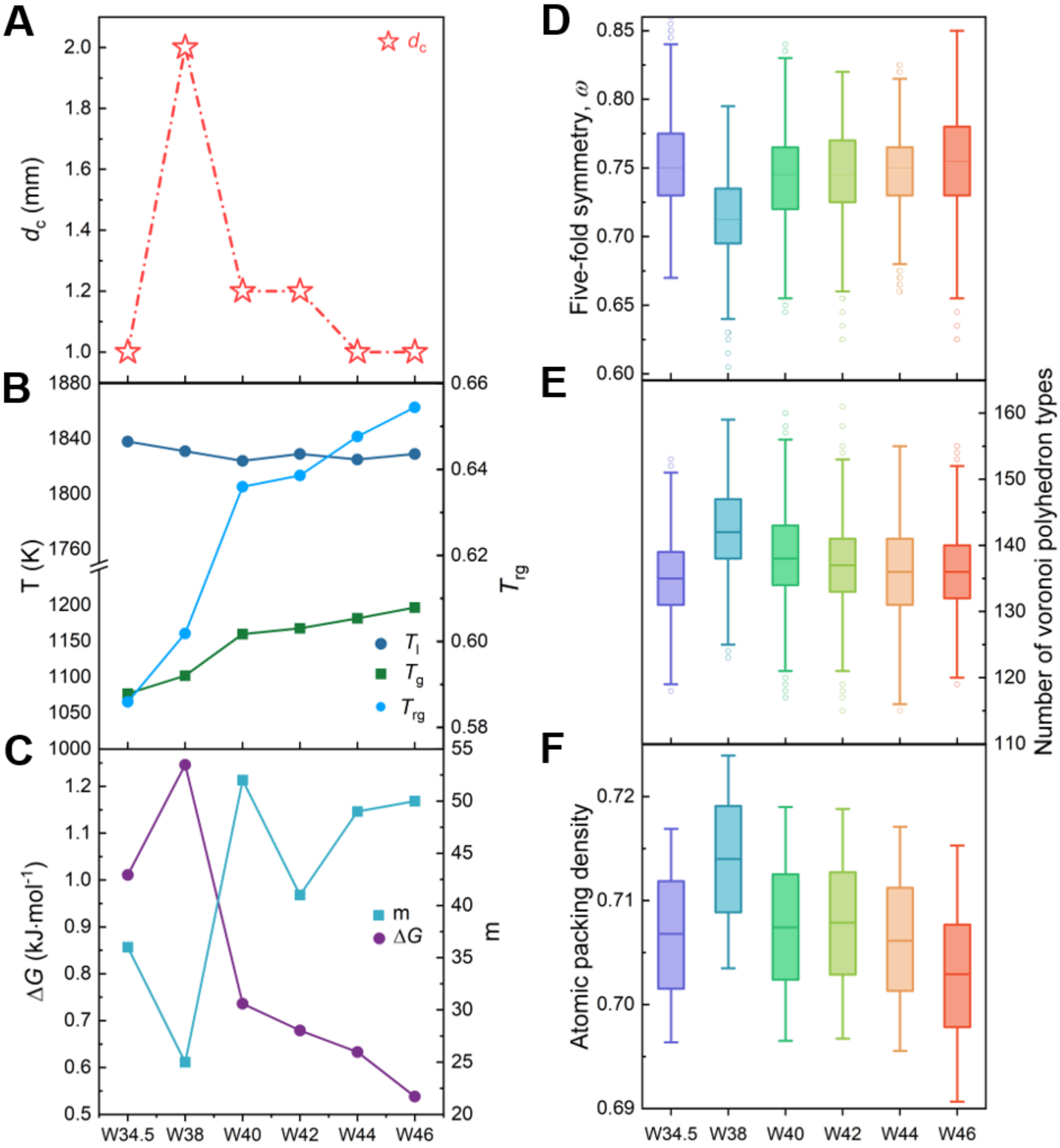

**Fig. 4 Thermodynamic and kinetic parameters and structural characteristics of W-Co-Ta-B BMGs and their correlations with glass forming ability, quantified by the critical casting diameter ($d_c$).** (**A**) $d_c$ as a function of W content. (**B**) Compositional dependence of the liquidus temperature ($T_l$), glass transition temperature ($T_g$), and reduced glass transition temperature ($T_{rg}$). (**C**) Compositional dependence of the liquid fragility ($m$) and excess Gibbs free energy ($\Delta G$). (**D**) Compositional dependence of the average five-fold symmetry parameter ($w$). (**E**) Number of distinct Voronoi-polyhedron types as a function of composition. (**F**) Atomic packing density as a function of composition.

Crystallization-pathway complexity provides an additional factor. Crystallization becomes increasingly difficult when transformation from the liquid requires extensive topological rearrangement and chemical partitioning (*31*). Unlike polymorphic crystallization in pure metals or simple solid solutions, BMG-forming alloys often crystallize through non-polymorphic pathways involving multiple compositionally distinct phases (*56*). Several observations indicate that such complexity is important in W-Co-Ta-B BMGs. First, all studied compositions exhibit multiple crystallization events over a broad temperature range (**Fig. 1D**), indicative of multi-stage crystallization involving several competing crystalline products. Second, X-ray diffraction analysis of partially crystallized W38 and W44 alloys, obtained by intentionally increasing the casting diameter to 3 mm, reveals multiple crystalline phases, including $Co_7W_6$, $W_2B$, and CoWB phases (**fig. S6**). Third, kinetic analysis of the W44 BMG using DSC at different heating rates yields an apparent crystallization activation energy ($E_x$) of approximately 946 kJ/mol (**fig. S7**), among the highest ever reported for BMGs (*57*). These observations indicate that crystallization in the W-Co-Ta-B system involves exceptionally large kinetic barriers and requires extensive chemical partitioning and topological rearrangement to form the competing crystalline phases.

The critical role of the Frank-Kasper phase is further highlighted by comparison with the non-glass-forming alloy $W_{59}Co_{12}Ta_5B_{24}$ (hollow symbol in **Fig. 1A**). Although this composition also crystallizes into multiple phases, including W, $W_2B$, and CoWB, it does not form $Co_7W_6$ Frank-Kasper phase and cannot be vitrified as a 1-mm rod (**fig. S6C**). This comparison indicates that the role of the Frank-Kasper phase extends beyond phase multiplicity to its unique structural characteristics. The complex polytetrahedral framework and abundant icosahedral motifs associated with the $Co_7W_6$ Frank-Kasper phase provide additional structural frustration and increase the extent of atomic rearrangement required during crystallization. These observations support the Frank-Kasper-phase-guided design concept and suggest that structural inheritance from complex intermetallic phases can provide an effective pathway for stabilizing supercooled metallic liquids.

Because crystallization pathways are strongly influenced by the local atomic configurations, the atomic structure of a metallic glass can directly affect phase selection, nucleation barriers, and transformation kinetics. This connection between local structure and crystallization complexity motivates a closer examination of the atomic-scale motifs in the W-Co-Ta-B BMGs. Nanodiffraction reveals strong five-fold rotational order, whereas AIMD simulations show that more than 60% of local atomic environments are icosahedral-like Voronoi polyhedra. Such extensive five-fold local order favors glass formation by combining efficient local packing with incompatibility with long-range translational periodicity, thereby introducing geometric frustration against crystallization.

To quantify five-fold ordering, we calculated the five-fold-symmetry parameter, $w$, following the Voronoi-based method developed by Hu *et al. (58)* (Methods). This parameter has been shown to correlate with the dynamic slowdown accompanying vitrification across a broad range of metallic-glass systems. High-GFA Pd-, Cu-, Zr-, Ni-, and Mg-based BMGs typically exhibit $w$ values near 0.5 (*58*), whereas the W-Co-Ta-B BMGs exhibit $w \approx 0.71$ for W38 and 0.75 for the remaining compositions (**Fig. 4D**), demonstrating unusually high five-fold local order. W38 nevertheless exhibits the highest GFA despite its slightly lower $w$. This observation refines the structural interpretation of glass formation: abundant five-fold order strongly promotes dense packing and frustrates translational periodicity, but five-fold order alone is insufficient to determine GFA. Excessive structural similarity to five-fold-rich crystalline states could instead reduce the structural mismatch with quasicrystalline or Frank-Kasper-type phases and thereby facilitate their nucleation. Five-fold local order should therefore be regarded as a highly favorable, but not sufficient, structural condition for exceptional glass formation.

AIMD simulations further indicate that GFA depends not only on abundant five-fold order but also on a broad diversity of geometrically distorted local motifs. Ideal icosahedral Voronoi polyhedra account for less than 6% of atomic environments, whereas most icosahedral-like motifs are distorted variants (**Fig. 3D**). These distorted motifs provide a broad spectrum of local packing environments that enable efficient medium-range packing without long-range periodicity. Such structural dispersity also increases the topological rearrangement required to transform the amorphous structure into competing crystalline phases such as $Co_7W_6$, providing a structural basis for the experimentally observed multi-stage crystallization behavior. Chemical complexity adds another dimension: densely packed W- and Co-centered icosahedral-like polyhedra coexist with B-centered prismatic motifs stabilized by strong directional metal-B interactions. The hybrid assembly accommodate distinct chemical and packing preferences while preserving a metastable disordered configuration (*59, 60*). Chemical complexity can therefore increase the diversity of local structural motifs and broaden the distribution of Voronoi polyhedron types, requiring more extensive atomic rearrangements to form any specific crystalline phase.

Both the number of distinct polyhedron types and atomic packing density vary in concert with measured GFA across the W-Co-Ta-B alloy series (**Fig. 4, A, E,** and **F**). W38 combines pronounced five-fold order with the greatest structural diversity and efficient overall packing. These observations suggest that GFA is governed not simply by the packing efficiency or stability of an individual short-range-order motif, but by the collective organization of a diverse population of competing structural units. The coexistence of pronounced five-fold local order, efficient atomic packing, chemically distinct metal- and metalloid-centered motifs, and high structural dispersity therefore provides a coherent structural explanation for the enhanced GFA of the W-Co-Ta-B BMGs. Importantly, although the number of distinct polyhedron types and atomic packing density provide useful structural indicators of GFA, both require experimental or atomistic structural information obtained after candidate compositions have been identified. Like $T_{\mathrm{rg}}$ and liquid fragility, these descriptors are therefore more useful for rationalizing GFA than for *a priori* prediction.

The atomic-scale features of W-based BMGs also help rationalize their exceptional thermomechanical properties. The W-Co-Ta-B BMGs combine record-high $T_{\mathrm{g}}$ and Young’s modulus with ultrahigh hardness and wear resistance over a wide range of temperature. Strong directional bonding involving metalloid elements, particularly B, can substantially enhance strength and thermal stability (*61, 62*), while interconnected icosahedral-like structures can contribute to local shear stiffness (*61*). To probe the chemical origin of this structural stability, crystal orbital overlap population (COOP) analysis was performed on representative AIMD configuration to resolve electronic-overlap contributions near the Fermi level ($E_{\mathrm{f}}$). COOP analysis of W44 shows that Co-W pairs constitute 27.8% of analyzed nearest-neighbor pairs but contribute 38.3% of the absolute COOP area within $E_{\mathrm{f}} \pm 1$ eV (**fig. S8**), demonstrating a disproportionately large contribution to electronic overlap near the Fermi level. W-W interactions contribute 19.5% of the near-$\mathrm{E_f}$ overlap area, whereas B-W and Co-B pairs contribute 11.3% and 10.6%, respectively. Thus, stabilization of the amorphous network cannot be attributed to a single bond type; rather, substantial contributions arise from both metal-metal and metal-metalloid interactions. Orbital-resolved integrated crystal orbital overlap population (ICOOP) analysis further identifies strong Co-4s/W-6s and W-6s/W-6s overlap together with W-5d/W-5d, B-2p/W-5d, Co-4s/Co-4s, Ta-6s/W-6s, and Co-3d/W-5d contributions (**fig. S8D**). The amorphous network therefore combines broad metallic orbital overlap with directional metal-metalloid hybridization. This mixed bonding character chemically reinforces the densely packed five-fold structural network rather than leaving it stabilized by geometry alone. The combination of interconnected five-fold order and strong chemical bonding reduces the population of weakly connected, loosely packed regions and increases the energetic cost of cooperative atomic rearrangement. This structural and chemical stabilization is consistent with the exceptionally high elastic stiffness, $T_{\mathrm{g}}$, resistance to thermal softening, and large crystallization activation energy.

In summary, the development of millimeter-scale W-based BMGs opens new opportunities for high-temperature and extreme-environment applications. The W-Co-Ta-B alloys combine exceptionally high glass transition temperatures, elastic stiffness, hardness, and wear resistance, achieving properties that are difficult to access in other BMGs and engineering alloys. Importantly, their raw-material costs are substantially below those of noble refractory BMGs based on Ir or Re, and remain comparable to conventional Fe-, Ni-, and Mo-based systems. The significantly reduced critical cooling rate required for vitrification is compatible with advanced manufacturing technologies such as laser additive manufacturing, offering a potential pathway toward scalable fabrication of complex W-based BMG components.

Beyond the W-Co-Ta-B system, the Frank-Kasper-phase-guided strategy provides a physically transparent route for the *a priori* identification of BMG-forming compositions. Unlike many GFA descriptors, which primarily rationalize glass formation after candidate alloys have been identified, the icosahedral-rich Frank-Kasper phases provide compositional and structural prototypes that can directly guide the initial search toward regions predisposed to geometric frustration and complex crystallization pathways. In principle, this strategy should extend to other alloy systems containing suitable Frank-Kasper or related complex intermetallic phases, providing a broadly applicable framework for accelerating the discovery of new BMG families.

# Materials and Methods

## Sample preparation

W-Co-Ta-B alloy ingots were prepared by vacuum arc melting from elemental materials (99.9 wt.% W, 99.9 wt.% Co, 99.9 wt.% Ta, and 99.8 wt.% B) under a high-purity argon atmosphere. Each alloy ingot was flipped and remelted ten times to ensure compositional homogeneity. The homogenized ingots were suction-cast into cylindrical rods of different diameters using a water-cooled copper mold for BMG fabrication.

## Structural characterization

The phase structures of the as-cast specimens were characterized using a SHIMADZU XRD-7000 X-ray diffractometer with Cu Kα radiation. TEM samples were prepared from melt-cast $W_{44}Co_{33}Ta_5B_{18}$ and $W_{38}Co_{41}Ta_5B_{16}$ samples. The samples were first sectioned using a Zeiss Auriga Focused Ion Beam (FIB), attached to a copper support grid, and thinned by ion milling. Final thinning was preformed using low-energy argon ion milling in a Nanomill to reduce surface damage. Both samples contained regions with thicknesses of ~15 nm estimated from the transmitted beam intensity in the diffraction pattern. Four-dimensional scanning transmission electron microscopy (4D-STEM) data were collected using an aberration-corrected FEI Titan microscope operating at 200 kV with a probe size of approximately 0.5 nm. Data collected from multiple positions in each sample were analyzed using correlation symmetry analysis (*46*). Partial structure factors were calculated following the method in Ref. (*63*) and electron cross sections were calculated using the method outlined by Lobato (*64*).

Neutron diffraction data were collected on the Nanoscale-Ordered Materials Diffractometer (NOMAD) beamline at the Spallation Neutron Source (SNS), Oak Ridge National Laboratory. A rod-shaped as-cast W44 sample was mounted in a 2-mm-diameter glass capillary with a wall thickness of 0.01 mm. The wavelength range used in the experiment was 0.1-3 Å. Data were collected for an integrated accelerator proton charge of 8 C, corresponding to 96 min of counting time at a full power of 1.4 MW. The observed intensities were normalized to scattering from a vanadium rod, with corrections for absorption and multiple scattering, and background scattering from the empty quartz capillary and the instrument was subtracted.

## Ab initio molecular dynamics simulations

Ab initio molecular dynamics (AIMD) simulations were performed using the Vienna Ab initio Simulation Package (VASP) to model representative amorphous structures of the W-Co-Ta-B alloys. For each simulated composition, 200 atoms were randomly distributed in a periodic simulation cell whose volume was estimated from the experimental density. This construction provided a chemically random starting configuration with a physically reasonable density. Projector-augmented-wave potentials and the Perdew-Burke-Ernzerh of generalized-gradient approximation were used to describe the ion-electron interactions and exchange-correlation functional, respectively. The plane-wave energy cutoff was set to 520 eV, and Brillouin-zone integrations were carried out at the Gamma point because of the large supercell.

The AIMD simulations included structural relaxation, high-temperature equilibration, rapid cooling, and room-temperature equilibration. The initial random structures were first relaxed under a fixed simulation cell. The relaxed structures were then heated to 3000 K and equilibrated in the canonical ensemble using a Nose-Hoover thermostat. The equations of motion were integrated using the velocity-Verlet algorithm with a 2-fs time step, and the liquid was held at 3000 K for 10 ps. The liquid configurations were subsequently cooled to 300 K at a rate of $5 \times 10^{13}$ K $s^{-1}$ using a 1-fs time step, followed by equilibration at 300 K for 10 ps. Configurations from the final room-temperature trajectory were used for radial distribution function (RDF), coordination-number, and Voronoi-polyhedral analyses.

## Definition of the five-fold symmetry parameter based on Voronoi analysis

Voronoi tessellation was employed to quantify the local structural symmetry of the simulated atomic configurations. The average degree of local five-fold symmetry ($w$) was calculated following the method proposed by Hu et al. (*58*) as:

$$w = \sum f_i^5 \times P_i$$

where $f_i^5$ denotes the fraction of five-edged faces in the $i$-th type of Voronoi polyhedron and $P_i$ denotes the fraction of the $i$-th type of Voronoi polyhedron. Specifically, $f_i^5$ is defined as:

$$f_i^5 = \frac{n_i^5}{\sum_{k=3,4,5,6} n_i^k}$$

Here $n_i^k$ denotes the number of $k$-edged faces in $i$-th type of Voronoi polyhedron.

## Characterization of thermophysical properties

Glass transition and crystallization behaviors of W-Co-Ta-B BMGs were characterized using a simultaneous thermal analyzer (NETZSCH STA 409PC) under flowing high-purity argon, at a heating rate of 20 K/min. Non-isothermal crystallization measurements of the W44 BMG were conducted at heating rates ranging from 5 K/min to 40 K/min. The crystallization activation energy was calculated based on the Kissinger model (*65*):

$$\ln\left(\frac{\beta}{T^2}\right) = -\frac{E}{RT} + constant$$

where $\beta$ denotes the heating rate, $R$ the gas constant, and $T$ the peak temperature of the primary crystallization process. The heating time from room temperature (298 K) to $T_{\mathrm{pf}}$ ($T_{\mathrm{pf}}$ is peak temperature of the first exothermic crystallization event in the W-based BMGs) is defined as (*66*):

$$t = \frac{(T_{pf} - 298)}{\beta}$$

Combining this expression with the Kissinger equation gives the continuous-heating transformation function:

$$t = \exp(\frac{E}{RT_{pf}} - constant)\frac{(T_{pf} - 298)}{{T_{pf}}^2}$$

The melting behavior of the as-cast W-Co-Ta-B BMGs was measured using a high-temperature simultaneous thermal analyzer (NETZSCH STA 449F5) at 20 K/min under flowing argon. Melting enthalpy ($\Delta H_f$) was obtained by integrating the endothermic melting peaks. The excess Gibbs free energy, $\Delta G$, defined as the Gibbs free-energy difference between the supercooled liquid and crystalline state at the glass transition temperature, was calculated using the classical thermodynamic expression:

$$\Delta G(T_g) = \frac{\Delta H_f(T_l - T_g)}{T_l}$$

The viscosity of W-Co-Ta-B BMGs within the supercooled liquid region was determined using a thermomechanical analyzer (NETZSCH TMA 402 F3) under a high-purity argon atmosphere. Cylindrical amorphous specimens (1 mm in diameter, 3 mm in length) were heated to the crystallization onset temperature at a heating rate of 10 K/min under a constant static load of 1 N. Viscosity values were calculated from the following equation (*67*):

$$\eta = \frac{\sigma}{3\dot{\varepsilon}}$$

where $\sigma$ denotes the flow stress, and $\dot{\varepsilon}$ denotes the strain rate extracted from the thermomechanical analysis (TMA) curves.

## Characterization of mechanical properties

Uniaxial quasi-static compression tests were performed using a universal mechanical testing machine (CMT5504) at a constant strain rate of $1 \times 10^{-4}$/s. Cylindrical BMG specimens with an aspect ratio (diameter to height) of 1:2 were used. Five replicate tests were carried out for each alloy composition to ensure data reproducibility. Young’s modulus of the W-Co-Ta-B BMGs was measured by continuous stiffness measurement using a nanoindenter (Agilent G200, KLA) fitted with a calibrated Berkovich diamond probe. Temperature-dependent Vickers hardness measurements of the $W_{44}Co_{33}Ta_5B_{18}$ BMG were performed under high-purity argon to minimize oxidative surface degradation, using high-temperature Vickers hardness tester (HTV-PHS30) with an indentation load of 1 kg. Five valid indentations were implemented at each testing temperature.

High-temperature reciprocating tribological measurements of the $W_{44}Co_{33}Ta_5B_{18}$ BMG were performed using a multifunctional tribometer (UMT-Tribolab) under ambient air. A 6-mm-diameter polycrystalline $Al_2O_3$ sphere was used as the tribological counterpart. All tribological measurements were performed under constant conditions: a normal contact load of 5 N, a single-stroke length of 10 mm, a reciprocating frequency of 2 Hz, and a total sliding duration of 30 min. Post-test three-dimensional wear-track topographies were acquired using a surface profiler (Bruker DektakXT) to calculate the volumetric wear loss.

## Acknowledgements

C.F. and P.M.V. gratefully acknowledge support from the Wisconsin Centers for Nanoscale Technology and the Wisconsin Materials Research Science and Engineering Center. Funding: This work was funded by the National Natural Science Foundation of China (grants 52471183 and 52071276 to S. G.), the Fundamental Research Funds for the Central Universities (grant SWU-XDJH202313 to S. G.) and the US National Science Foundation (grant DMR-2204632 to P.M.V.)

## Author Contributions

S. G. and Wen C. conceived and oversaw the project. L. L., S. Z., J. L., S. G., and Wen C. conducted sample synthesis, thermomechanical characterization, and data analyses. C. L. and Wei C. performed the simulations. C. F. and P. M. V. planned the 4D STEM experiments and collected and analyzed the data. J. C. N. and K. A. performed the neutron diffraction experiments. All authors discussed the results and contributed to the writing of the paper.

## Competing interests

The authors declare that they have no competing interests.

## Data, code, and materials availability

The data, code, and materials that support the findings of this study are available from the corresponding author upon request.

## Supplementary Materials

Figs. S1 to S8

Tables S1 to S8

References

# Supplementary Materials for

## Tungsten-based bulk metallic glasses

Limin Lai *et al.*

Corresponding authors: wchen226@buffalo.edu (Wei Chen); sfguo@swu.edu.cn (Shengfeng Guo); wchen001@usc.edu (Wen Chen)

**The PDF file includes:**

Figs. S1 to S8
Tables S1 to S8
References

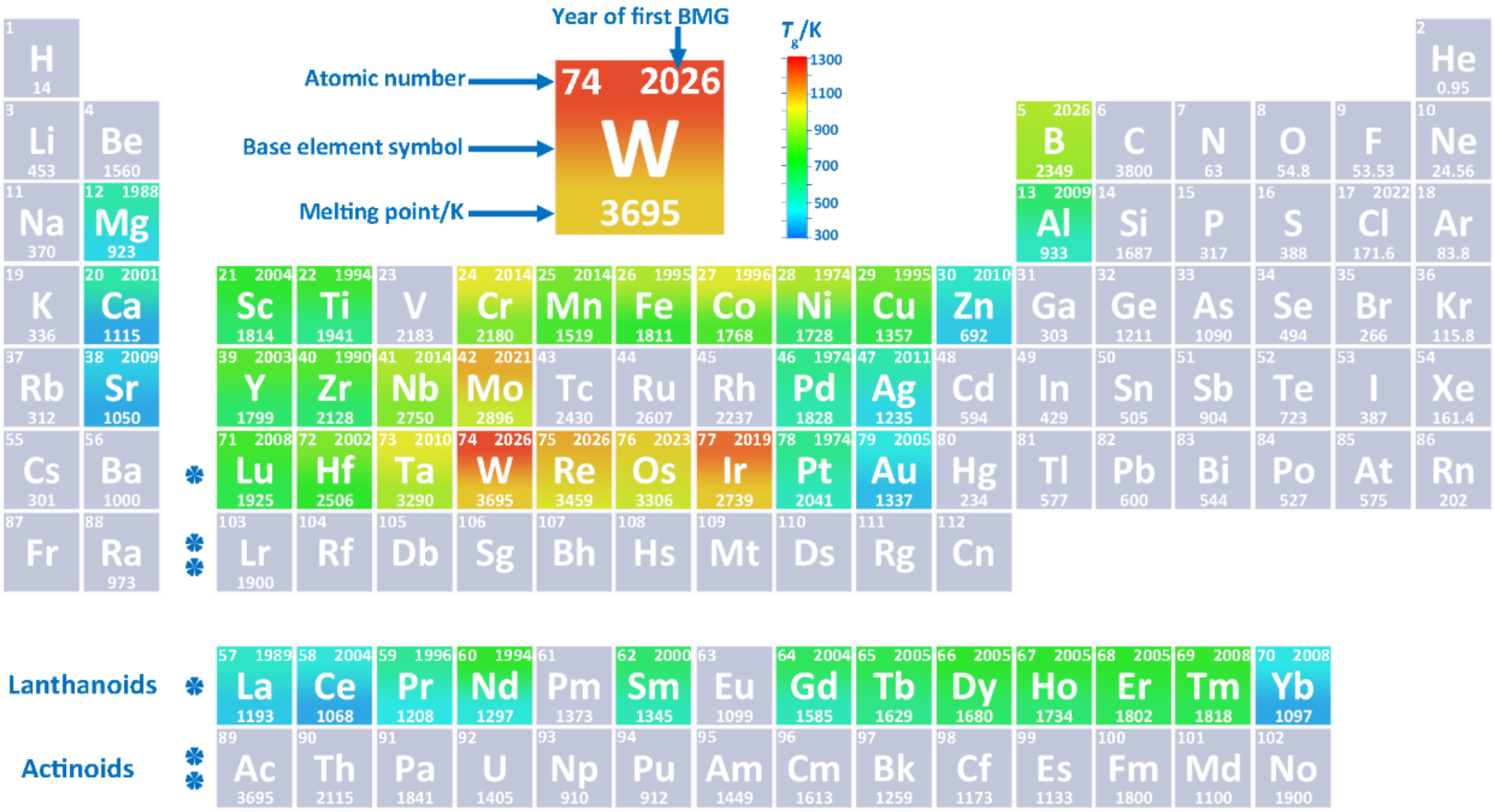

**Fig. S1 Development history of different families of BMGs.** Each panel lists the base element, its melting point, and the year in which the first BMG of such family was reported (*5-8, 68-101*). Background colors denote the glass transition temperature ($T_g$) of the corresponding first BMG in such family according to the color scale shown in the legend.

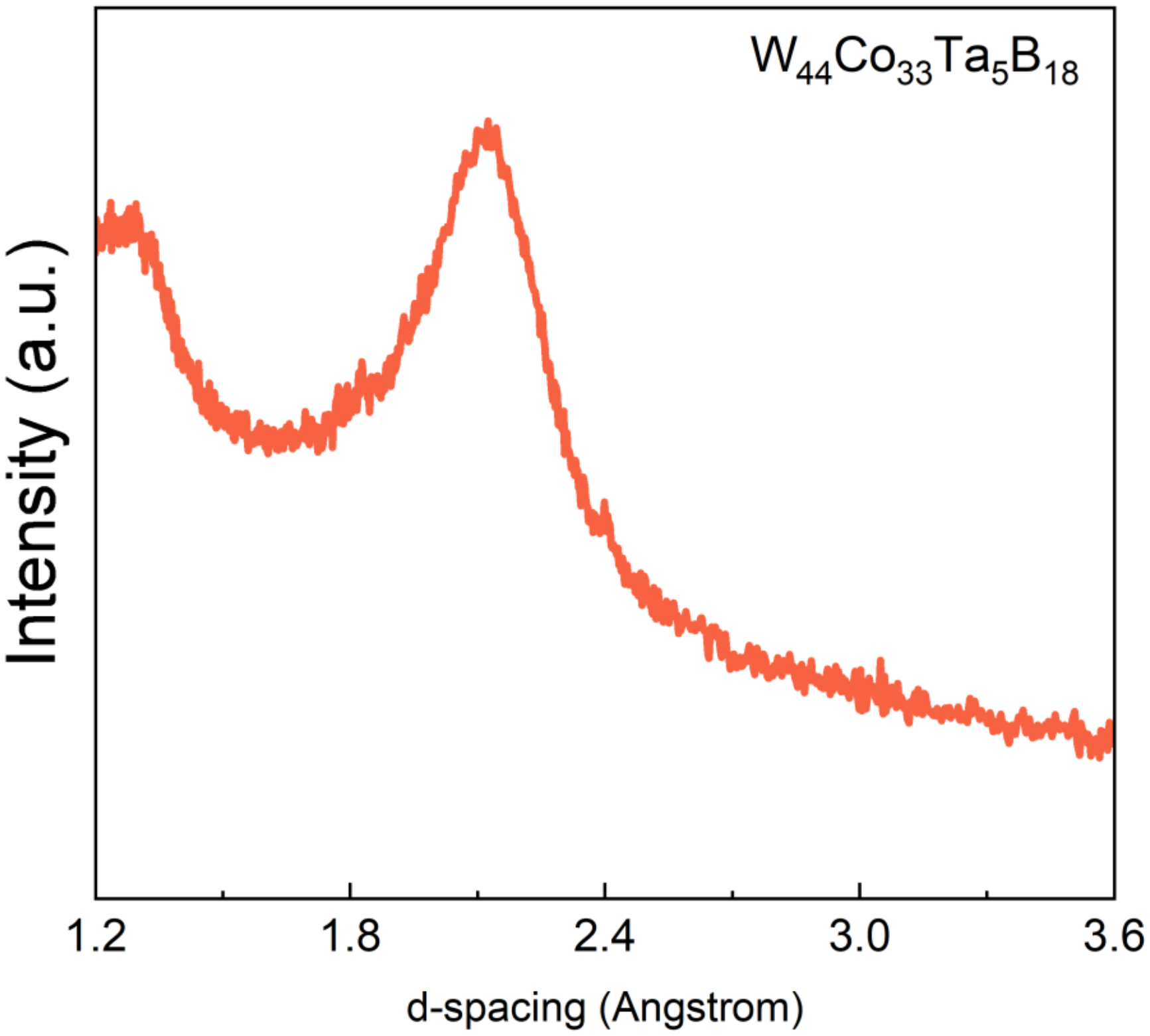

**Fig. S2 Neutron diffraction pattern of the as-cast $W_{44}Co_{33}Ta_5B_{18}$ BMG specimen with a diameter of 1 mm.**

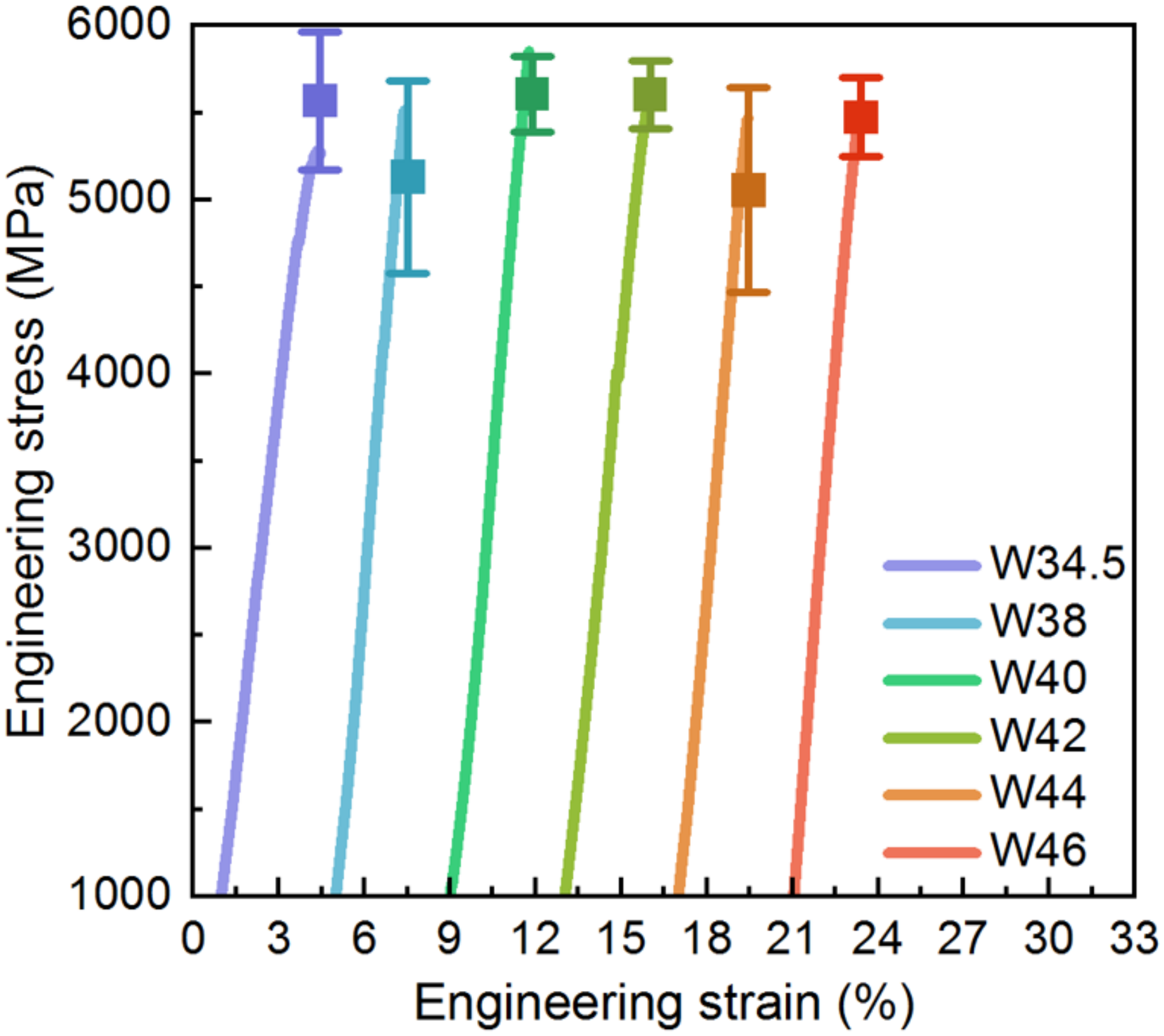

**Fig. S3 Compressive engineering stress-strain curves for the W-Co-Ta-B BMGs.**

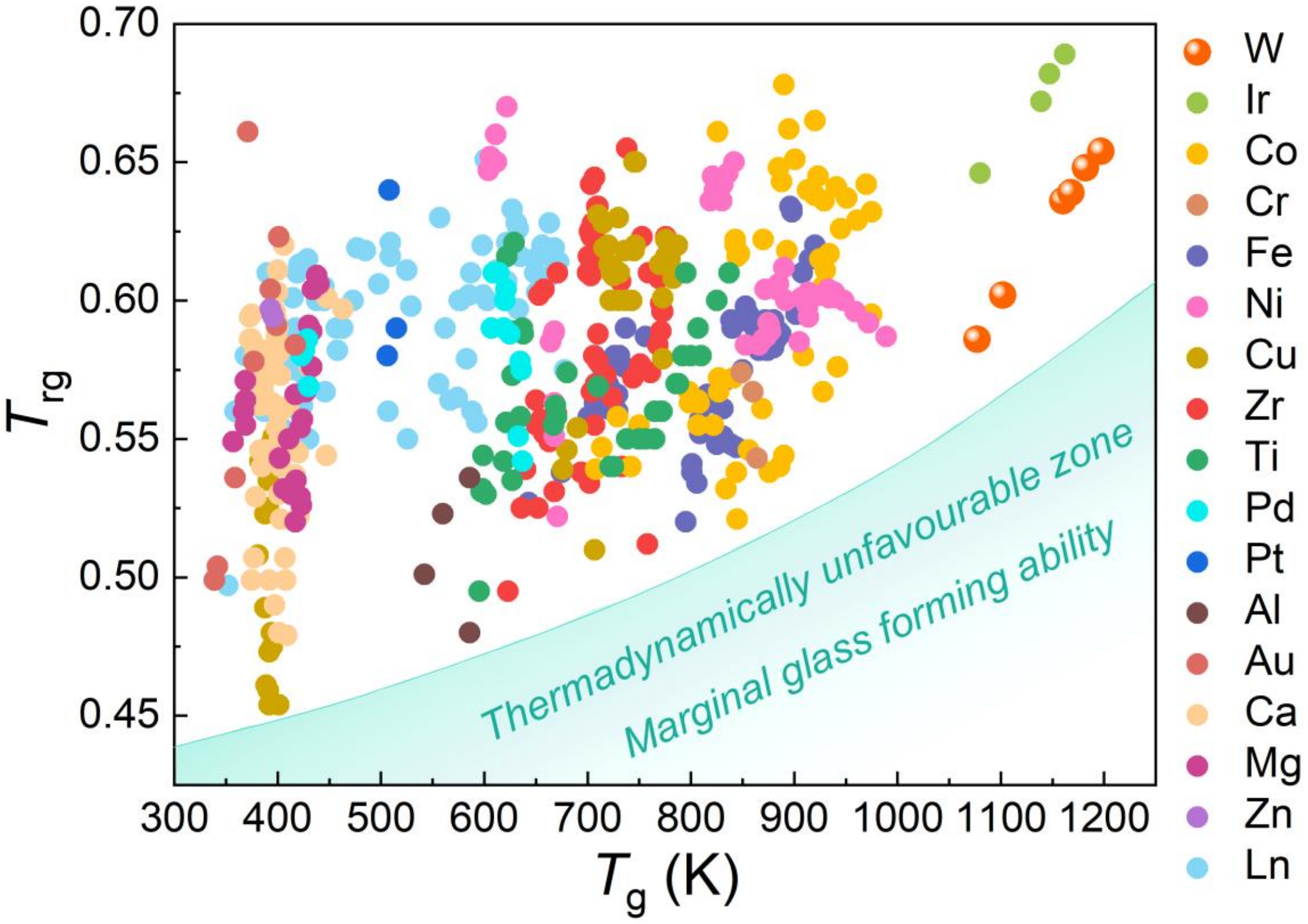

**Fig. S4 Glass transition temperature ($T_g$) and reduced glass transition temperature ($T_{rg}$) of W-Co-Ta-B BMGs compared with other BMGs reported in the literature.** As $T_g$ increases, the minimum $T_{rg}$ required for bulk glass formation also shifts to higher values, indicating increasingly stringent thermodynamic requirements for vitrification. For high-$T_g$ BMGs, atomic mobility remains appreciable over a broad high-temperature range, increasing the opportunity for crystallization during cooling. A higher $T_{rg}$ therefore becomes increasingly important for narrowing the relative temperature interval between the liquidus and glass transition and suppressing crystallization before vitrification. The literature data are summarized in table S6.

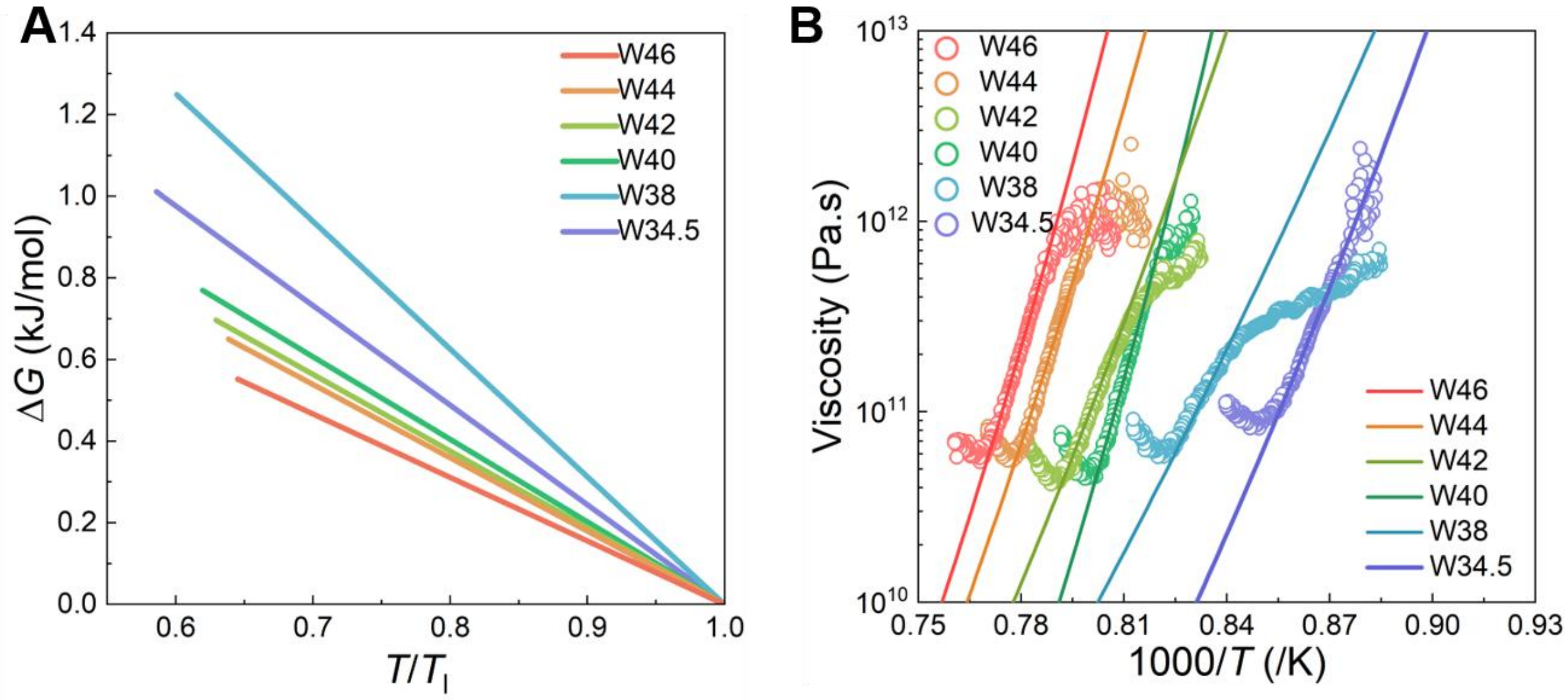

**Fig. S5 Thermodynamics and kinetic characteristics of W-Co-Ta-B BMGs.** (**A**) Excess Gibbs free energy between the supercooled liquid and crystalline states for the W-Co-Ta-B alloys. (**B**) Viscosity of the W–Co–Ta–B BMGs plotted as a function of reciprocal temperature normalized by the glass transition temperature $T_g$. Open circles denote experimental data, and solid lines represent the fitting curves using the Vogel–Fulcher–Tammann (VFT) equation. The excess Gibbs free energy ($\Delta G$) at $T_g$ and the liquid fragility ($m$) are summarized in table S7.

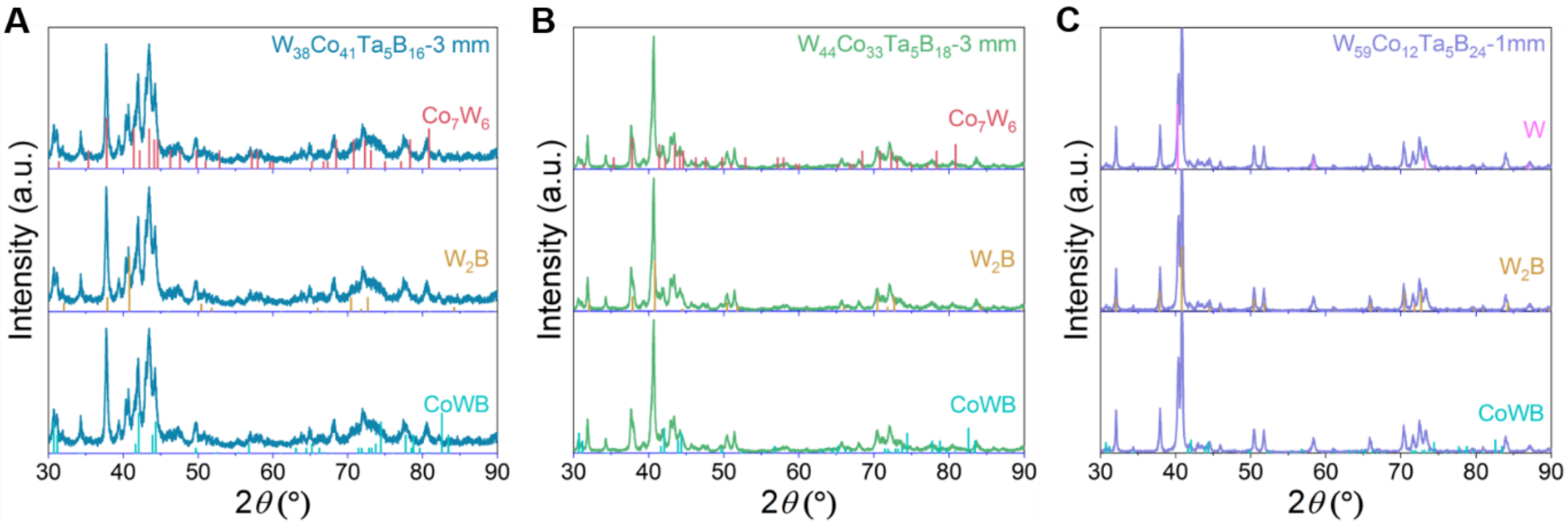

**Fig. S6 X-ray diffraction patterns of crystalline W-Co-Ta-B alloys.** (**A**) 3 mm-diameter $W_{38}Co_{41}Ta_5B_{16}$. (**B**) 3 mm-diameter $W_{44}Co_{33}Ta_5B_{18}$. (**C**) 1 mm-diameter $W_{59}Co_{12}Ta_5B_{24}$. Note that $W_{38}Co_{41}Ta_5B_{16}$ and $W_{44}Co_{33}Ta_5B_{18}$ are BMG formers with a critical casting diameter of 2.0 mm and 1.0 mm, respectively, while $W_{59}Co_{12}Ta_5B_{24}$ is not a BMG former but a comparison crystalline counterpart in this study.

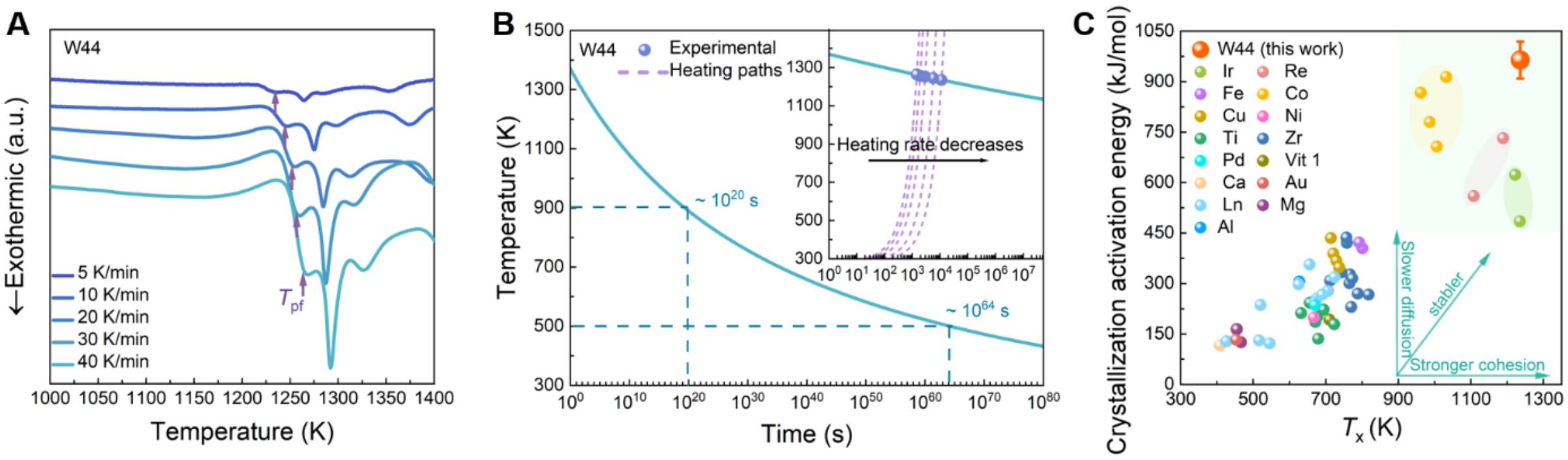

**Fig. S7 Crystallization characteristics and thermal stability of the W44 BMG.** (**A**) DSC traces of the W44 BMG measured at different heating rates. The $T_{pf}$ is peak temperature of the first exothermic crystallization event. (**B**) Continuous-heating-transformation diagram for the primary crystallization of the W44 BMG. The dashed lines in the upper-right inset represent heating profiles at rates ranging from 5 to 40 K/min. (**C**) Comparison of the crystallization activation energy and crystallization temperature ($T_x$) of the W44 BMG with those of other reported BMG systems. The literature data are summarized in table S8.

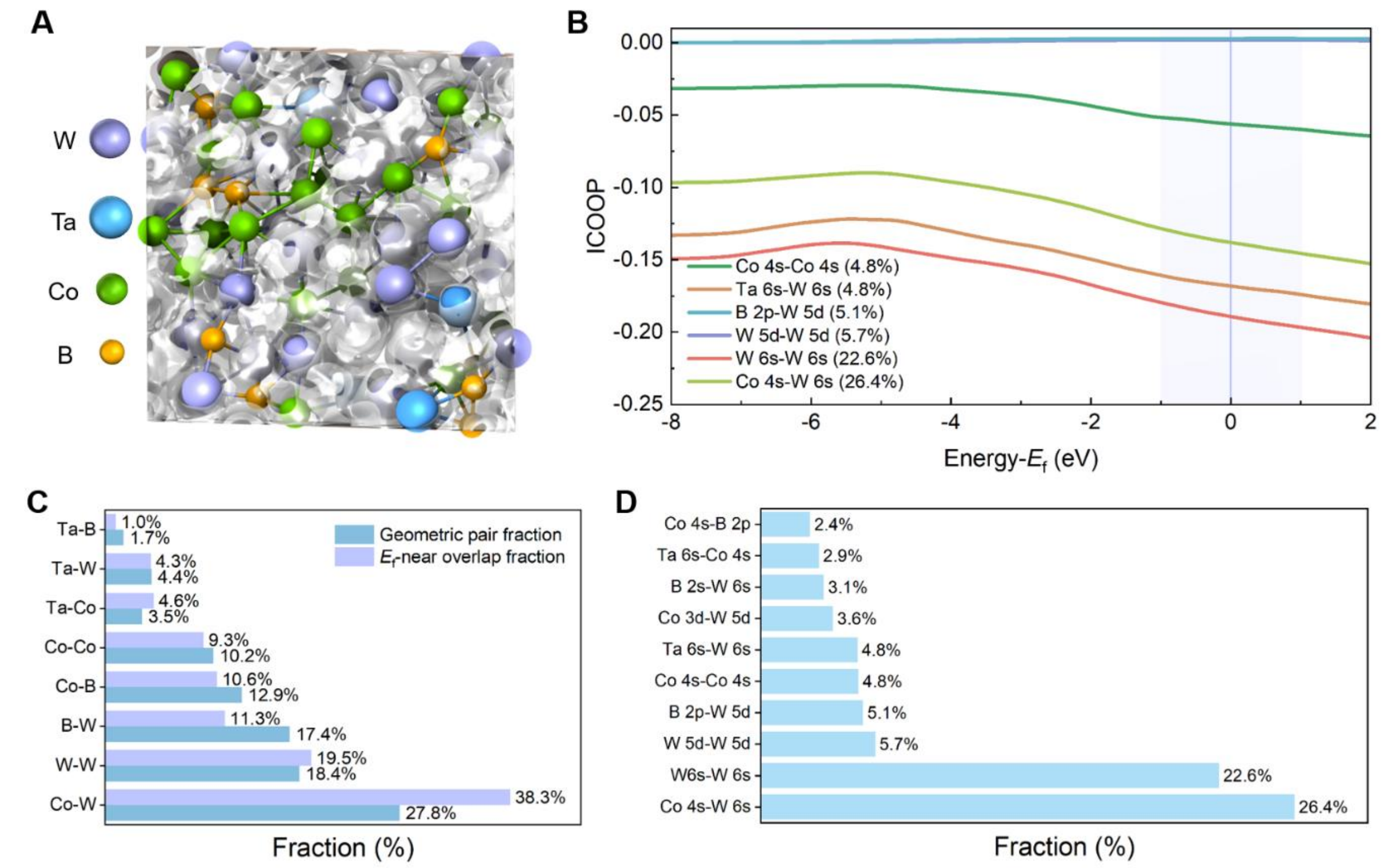

**Fig. S8 Bonding characteristics and electronic structure analysis of the W44 BMG.** (**A**) Representative charge-density distribution obtained from ab initio molecular dynamics (AIMD) simulations. (**B**) Dominant bonding channels ranked by their contributions to the total integrated crystal orbital overlap population (ICOOP). (**C**) Comparison between the geometric pair fraction and the orbital-overlap fraction within $E_f \pm 1$ eV. (**D**) Leading orbital-resolved contributions to the total ICOOP obtained from LOBSTER analysis.

**Table S1.** Relationship between glass transition temperature ($T_g$) and Young’s modulus ($E$) for different BMGs.

| Composition | $T_g$ (K) | $E$ (GPa) | Ref. |
| --- | --- | --- | --- |
| $W_{46}Co_{31}Ta_5B_{18}$ | 1197 | 324 | This work |
| $W_{44}Co_{33}Ta_5B_{18}$ | 1182 | 320 | This work |
| $W_{42}Co_{35}Ta_5B_{18}$ | 1168 | 328 | This work |
| $W_{40}Co_{37}Ta_5B_{18}$ | 1160 | 318 | This work |
| $W_{38}Co_{41}Ta_5B_{16}$ | 1102 | 319 | This work |
| $W_{34.5}Co_{46}Ta_5B_{14.5}$ | 1077 | 313 | This work |
| $Re_{28}Co_{41}Ta_8B_{23}$ | 1001 | 252 | (*8*) |
| $Re_{29}Co_{38}Ta_9B_{24}$ | 1043 | 271 | (*8*) |
| $Re_{30}Co_{35}Ta_{10}B_{25}$ | 1064 | 271 | (*8*) |
| $Re_{31}Co_{32}Ta_{11}B_{26}$ | 1094 | 281 | (*8*) |
| $Re_{32}Co_{29}Ta_{12}B_{27}$ | 1113 | 292 | (*8*) |
| $Ta_{42}Ni_{40}Co_{18}$ | 983 | 170 | (*68*) |
| $Ir_{35}Ni_{20}Ta_{40}B_5$ | 1147 | 263 | (*5*) |
| $Ir_{29.8}Ta_{34.6}Ni_{29.3}Nb_{6.3}$ | 1100 | 191.5 | (*102*) |
| $(Os_{0.5}Co_{0.5})_{50}Ta_{10}B_{40}$ | 1022 | 276 | (*7*) |
| $(Os_{0.5}Co_{0.5})_{50}Ta_{12}B_{38}$ | 1028 | 281 | (*7*) |
| $(Os_{0.5}Co_{0.5})_{52}Ta_{10}B_{38}$ | 1016 | 275 | (*7*) |
| $(Os_{0.5}Co_{0.5})_{54}Ta_{10}B_{36}$ | 1010 | 274 | (*7*) |
| $(Os_{0.5}Co_{0.5})_{54}Ta_8B_{38}$ | 998 | 269 | (*7*) |
| $(Os_{0.5}Co_{0.5})_{56}Ta_{10}B_{34}$ | 1005 | 271 | (*7*) |
| $(Os_{0.5}Co_{0.5})_{56}Ta_6B_{38}$ | 983 | 255 | (*7*) |
| $Mo_{48}Co_{35}B_{17}$ | 1021 | 224 | (*6*) |
| $Mo_{51}Co_{34}B_{15}$ | 1044 | 270 | (*6*) |
| $Cr_{45}Co_{34}Nb_7B_{14}$ | 849 | 254 | (*103*) |
| $Cr_{50}Co_{29}Nb_7B_{14}$ | 860 | 261 | (*103*) |
| $Cr_{55}Co_{24}Nb_7B_{14}$ | 864 | 278 | (*103*) |
| $Cr_{36.75}Fe_{22.05}Mo_{14.7}C_{14.7}B_{9.8}Y_2$ | 971 | 244 | (*104*) |
| $Cr_{44.1}Fe_{14.7}Mo_{14.7}C_{14.7}B_{9.8}Y_2$ | 1000 | 249 | (*104*) |
| $Co_{43.5}Fe_{20}Ta_{5.5}B_{31.5}$ | 910 | 268 | (*105*) |
| $Co_{58}Ta_7B_{35}$ | 945 | 240.6 | (*106*) |
| $Co_{56}Ta_9B_{35}$ | 961 | 246.9 | (*106*) |
| $Co_{57}Ta_8B_{35}$ | 951 | 240.1 | (*106*) |
| $Co_{59.5}B_{32.5}Ta_8$ | 928 | 234 | (*107*) |
| $Co_{62}B_{30}Ta_8$ | 909 | 229 | (*107*) |
| $[(Fe_{0.9}Co_{0.1})_{0.75}B_{0.2}Si_{0.05}]_{96}Nb_4$ | 832 | 190 | (*108*) |
| $[(Fe_{0.8}Co_{0.2})_{0.75}B_{0.2}Si_{0.05}]_{96}Nb_4$ | 830 | 205 | (*108*) |
| $[(Fe_{0.7}Co_{0.3})_{0.75}B_{0.2}Si_{0.05}]_{96}Nb_4$ | 828 | 210 | (*108*) |
| $[(Fe_{0.5}Co_{0.5})_{0.75}B_{0.2}Si_{0.05}]_{96}Nb_4$ | 820 | 208 | (*108*) |
| $[(Fe_{0.6}Co_{0.4})_{0.75}B_{0.2}Si_{0.05}]_{96}Nb_4$ | 825 | 210 | (*108*) |
| $Fe_{71.7}B_{16.7}Si_{8.3}Zr_{3.3}$ | 866 | 174 | (*109*) |

**Continuation of Table S1**

| | | | |
|---|---|---|---|
| $Fe_{66.7}Co_{5}B_{16.7}Si_{8.3}Zr_{3.3}$ | 862 | 191 | (*109*) |
| $Fe_{56.7}Co_{15}B_{16.7}Si_{8.3}Zr_{3.3}$ | 853 | 200 | (*109*) |
| $Fe_{51.7}Co_{20}B_{16.7}Si_{8.3}Zr_{3.3}$ | 839 | 226 | (*109*) |
| $Fe_{72.5}B_{16.7}Si_{8.3}Hf_{2.5}$ | 850 | 203 | (*109*) |
| $Fe_{57.5}Co_{15}B_{16.7}Si_{8.3}Hf_{2.5}$ | 856 | 212 | (*109*) |
| $Fe_{52.5}Co_{20}B_{16.7}Si_{8.3}Hf_{2.5}$ | 853 | 217 | (*109*) |
| $Ni_{45}Ti_{20}Zr_{25}Al_{10}$ | 773 | 114 | (*110*) |
| $Ni_{40}Cu_{6}Ti_{16}Zr_{28}Al_{10}$ | 765 | 111 | (*110*) |
| $Ni_{40}Cu_{5}Ti_{17}Zr_{28}Al_{10}$ | 762 | 133.9 | (*110*) |
| $Ni_{40}Cu_{5}Ti_{16.5}Zr_{28.5}Al_{10}$ | 763 | 122 | (*110*) |
| $Ni_{56}Co_{3}Nb_{28}Hf_{8}Sn_{5}$ | 864 | 144.1 | (*111*) |
| $Ni_{59}Zr_{19}Ti_{11}Nb_{6}Si_{3}Sn_{2}$ | 840 | 129.6 | (*111*) |
| $Ni_{40}Cu_{5}Zr_{28.5}Ti_{16.5}Al_{10}$ | 742 | 108.6 | (*111*) |
| $Ni_{44}Zr_{27.6}Ti_{18.4}Al_{10}$ | 754 | 107.6 | (*111*) |
| $Ni_{40}Cu_{4}Zr_{27.6}Ti_{18.4}Al_{10}$ | 738 | 107.9 | (*111*) |
| $Ni_{40}Cu_{2}Pd_{2}Zr_{27.6}Ti_{18.4}Al_{10}$ | 750 | 108.4 | (*111*) |
| $Ni_{62.5}Zr_{20}Nb_{15}Pd_{2.5}$ | 867 | 150 | (*112*) |
| $Ni_{60}Zr_{20}Nb_{15}Pd_{5}$ | 873 | 148 | (*112*) |
| $Ni_{57.5}Zr_{20}Nb_{15}Pd_{7.5}$ | 870 | 146 | (*112*) |
| $Ni_{55}Zr_{20}Nb_{15}Pd_{10}$ | 864 | 146 | (*112*) |
| $Ni_{52.5}Zr_{20}Nb_{15}Pd_{12.5}$ | 861 | 145 | (*112*) |
| $Cu_{52}Hf_{39}Al_{9}$ | 785 | 117.5 | (*113*) |
| $Cu_{49}Hf_{42}Al_{9}$ | 780 | 115 | (*113*) |
| $Cu_{45}Hf_{46}Al_{9}$ | 774 | 111.3 | (*113*) |
| $Cu_{50}Zr_{43}Al_{7}$ | 713 | 122 | (*114*) |
| $(Cu_{50}Zr_{43}Al_{7})_{99.5}Si_{0.5}$ | 719 | 106 | (*114*) |
| $(Cu_{50}Zr_{43}Al_{7})_{99}Si_{1}$ | 720 | 101 | (*114*) |
| $(Cu_{50}Zr_{43}Al_{7})_{98.5}Si_{1.5}$ | 737 | 102 | (*114*) |
| $(Cu_{50}Zr_{43}Al_{7})_{98}Si_{2}$ | 740 | 144 | (*114*) |
| $Cu_{52.5}Zr_{42.5}Ga_{5}$ | 733 | 105 | (*115*) |
| $Cu_{55}Zr_{40}Ga_{5}$ | 736 | 109 | (*115*) |
| $Cu_{42.5}Zr_{40}Ga_{7.5}$ | 744 | 111 | (*115*) |
| $Cu_{57.5}Zr_{40}Ga_{2.5}$ | 723 | 105 | (*115*) |
| $Ti_{40}Zr_{10}Cu_{34}Pd_{14}Ga_{2}$ | 667 | 93 | (*116*) |
| $Ti_{40}Zr_{10}Cu_{32}Pd_{14}Ga_{4}$ | 670 | 99 | (*116*) |
| $Ti_{40}Zr_{10}Cu_{28}Pd_{14}Ga_{8}$ | 680 | 100 | (*116*) |
| $Ti_{45}Zr_{20}Be_{35}$ | 597 | 96.8 | (*117*) |
| $Ti_{40}Zr_{25}Be_{35}$ | 598 | 99.6 | (*117*) |
| $Ti_{45}Zr_{20}Be_{30}Cr_{5}$ | 602 | 105.6 | (*117*) |
| $Ti_{40}Zr_{25}Be_{30}Cr_{5}$ | 599 | 94.8 | (*117*) |
| $Ti_{30}Zr_{35}Be_{35}$ | 595 | 98.5 | (*117*) |
| $Zr_{41}Ti_{14}Cu_{12.5}Ni_{10}Be_{22.5}$ | 645 | 101.2 | (*118*) |

**Continuation of Table S1**

| | | | |
| --- | --- | --- | --- |
| $Zr_{48}Nb_{8}Cu_{14}Ni_{12}Be_{18}$ | 656 | 93.7 | (*118*) |
| $Zr_{48}Nb_{8}Cu_{12}\ Fe_{8}Be_{24}$ | 658 | 95.7 | (*118*) |
| $Zr_{53}Al_{14}Ni_{10}Cu_{19}Y_{4}$ | 668 | 86 | (*118*) |
| $Zr_{54}Al_{15}Ni_{10}Cu_{19}Y_{2}$ | 714 | 92.1 | (*118*) |
| $Zr_{34}Ti_{15}Cu_{10}Ni_{11}Be_{28}Y_{2}$ | 650 | 109.8 | (*118*) |
| $Zr_{60}Nb_{5}Cu_{22.5}Pd_{5}Al_{7.5}$ | 683 | 80 | (*119*) |
| $Zr_{60}Ti_{6}Cu_{19}Fe_{5}Al_{10}$ | 644 | 70 | (*119*) |
| $Zr_{60}Nb_{5}Cu_{20}Fe_{5}Al_{10}$ | 623 | 72 | (*119*) |
| $Zr_{60}Cu_{20}Al_{10}Ni_{10}$ | 698 | 92.47 | (*120*) |
| $Zr_{60}Cu_{19}Al_{10}Ni_{10}Ta_{1}$ | 694 | 101.48 | (*120*) |
| $Zr_{60}Cu_{17}Al_{10}Ni_{10}Ta_{3}$ | 700 | 94.3 | (*120*) |
| $Zr_{60}Cu_{15}Al_{10}Ni_{10}Ta_{5}$ | 699 | 97.04 | (*120*) |
| $Pd_{25}Ni_{57}P_{18}$ | 583 | 112 | (*121*) |
| $Pd_{40}Ni_{40}P_{20}$ | 576 | 103 | (*121*) |
| $Pd_{50}Ni_{34}P_{16}$ | 565 | 110 | (*121*) |
| $Pd_{78}Si_{17}Cu_{5}$ | 635 | 96 | (*122*) |
| $Pd_{78}Si_{17}Ag_{5}$ | 636 | 97 | (*122*) |
| $Pd_{73}Si_{17}Ag_{5}Cu_{5}$ | 637 | 97 | (*122*) |
| $Pd_{75}Si_{17}Ag_{5}Cu_{3}$ | 625 | 96 | (*122*) |
| $Pd_{75}Si_{17}Ag_{3}Cu_{5}$ | 633 | 98 | (*122*) |
| $Pd_{77}Si_{15}Ag_{3}Cu_{5}$ | 619 | 94 | (*122*) |
| $Pd_{75}Si_{15}Ag_{5}Cu_{5}$ | 620 | 95 | (*122*) |
| $Pt_{30.8}Pd_{23.1}Ni_{23.1}P_{23}$ | 533 | 106 | (*123*) |
| $Au_{70}Cu_{5.5}Ag_{7.5}Si_{17}$ | 339 | 46.6 | (*124*) |
| $Au_{65}Cu_{10.5}Ag_{7.5}Si_{17}$ | 342 | 48.4 | (*124*) |
| $Au_{60}Cu_{15.5}Ag_{7.5}Si_{17}$ | 359 | 55.1 | (*124*) |
| $Au_{50}Cu_{25.5}Ag_{7.5}Si_{17}$ | 377 | 65.4 | (*124*) |
| $Au_{49}Ag_{5.5}Pd_{2.3}Cu_{26.9}Si_{16.3}$ | 401 | 74.4 | (*96*) |
| $Sc_{36}Al_{24}Co_{20}Y_{20}$ | 662 | 85.2 | (*32*) |
| $Er_{50}Al_{24}Co_{20}Y_{6}$ | 651 | 71.1 | (*32*) |
| $Sm_{40}Y_{15}Al_{25}Co_{20}$ | 590 | 57.1 | (*32*) |
| $Ho_{35}Y_{21}Al_{24}Co_{20}$ | 644 | 69.1 | (*32*) |
| $Dy_{46}Al_{24}Co_{18}Fe_{2}Y_{10}$ | 627 | 64.2 | (*32*) |
| $Tb_{36}Y_{20}Al_{24}Co_{20}$ | 619 | 63.6 | (*32*) |
| $Gd_{36}Al_{24}Co_{20}Y_{20}$ | 603 | 62.2 | (*32*) |
| $Nd_{60}Fe_{20}Co_{10}Al_{10}$ | 485 | 54.1 | (*32*) |
| $Pr_{60}Al_{10}Ni_{10}Cu_{20}$ | 417 | 37.2 | (*32*) |
| $La_{66}Al_{14}Cu_{10}Ni_{10}$ | 395 | 35.7 | (*32*) |
| $Ce_{68}Al_{10}Cu_{20}Fe_{2}$ | 352 | 30.8 | (*32*) |
| $Tm_{39}Y_{16}Al_{25}Co_{20}$ | 664 | 77.5 | (*90*) |
| $Tm_{55}Al_{25}Co_{20}$ | 678 | 72.2 | (*90*) |
| $Tm_{45}Y_{10}Al_{25}Co_{20}$ | 672 | 71.5 | (*90*) |

**Continuation of Table S1**

| | | | |
| --- | --- | --- | --- |
| $Tm_{27.5}Y_{27.5}Al_{25}Co_{20}$ | 664 | 68 | (*90*) |
| $Tm_{40}Zr_{15}Al_{25}Co_{20}$ | 704 | 73.8 | (*90*) |
| $Tm_{40}Y_{15}Al_{25}Co_{10}Ni_{10}$ | 668 | 79.4 | (*90*) |
| $Ce_{70}Al_{10}Ni_{10}Cu_{10}$ | 359 | 30.3 | (*125*) |
| $Gd_{40}Y_{16}Al_{24}Co_{20}$ | 598 | 62.2 | (*125*) |
| $Tb_{36}Y_{20}Al_{24}Co_{20}$ | 619 | 63.6 | (*125*) |
| $Sc_{36}Y_{20}Al_{24}Co_{20}$ | 662 | 85.2 | (*125*) |
| $Mg_{66}Zn_{30}Ca_{4}$ | 367 | 48.8 | (*126*) |
| $Mg_{66}Zn_{30}Ca_{2.5}Sr_{1.5}$ | 369 | 49.4 | (*126*) |
| $Mg_{58}Cu_{27}Zn_{5}Y_{10}$ | 427 | 55 | (*127*) |
| $Mg_{58}Cu_{25}Zn_{7}Y_{10}$ | 433 | 54.1 | (*127*) |
| $Mg_{61}Cu_{28}Gd_{11}$ | 419 | 50 | (*128*) |
| $(Mg_{61}Cu_{28}Gd_{11})_{99.5}Cd_{0.5}$ | 424 | 51 | (*128*) |
| $(Mg_{61}Cu_{28}Gd_{11})_{99}Cd_{1}$ | 425 | 52 | (*128*) |
| $(Mg_{61}Cu_{28}Gd_{11})_{98}Cd_{2}$ | 426 | 53 | (*128*) |
| $Ca_{57.5}Mg_{15}Zn_{27.5}$ | 392 | 41.9 | (*129*) |
| $Ca_{55}Mg_{17.5}Zn_{27.5}$ | 395 | 45.6 | (*129*) |
| $Ca_{52.5}M_{g20}Zn_{27.5}$ | 400 | 39.2 | (*129*) |
| $Ca_{52.5}Mg_{17.5}Zn_{30}$ | 402 | 43.6 | (*129*) |
| $Ca_{50}Mg_{20}Zn_{30}$ | 398 | 46 | (*129*) |
| $Zn_{40}Mg_{11}Ca_{31}Yb_{18}$ | 396 | 28.8 | (*130*) |

**Table S2.** Comparison of wear resistance ($R_w$) and Vickers hardness ($H_v$) among different BMGs.

| Composition | $H_v$ (GPa) | $R_w$ ($10^{12}$ Pa) | Ref. |
| --- | --- | --- | --- |
| $W_{44}Co_{33}Ta_5B_{18}$ | 16.3 | 3215.4 | This work |
| $Re_{28}Co_{41}Ta_8B_{23}$ | 16.1 | 588.0 | (*8*) |
| $Ir_{29.8}Ta_{34.6}Ni_{29.3}Nb_{6.3}$ | 13.9 | 377.34 | (*102*) |
| $Fe_{48}Cr_{15}Mo_{14}C_{15}B_6Y_2$ | 11.6 | 357.1 | (*37*) |
| $Fe_{44}Cr_{19}Mo_{14}C_{15}B_6Y_2$ | 12.1 | 757.6 | (*37*) |
| $Fe_{40}Cr_{23}Mo_{14}C_{15}B_6Y_2$ | 12.4 | 740.7 | (*37*) |
| $Fe_{44}Cr_{15}Mo_{18}C_{15}B_6Y_2$ | 12.5 | 588.2 | (*37*) |
| $Fe_{40}Cr_{19}Mo_{18}C_{15}B_6Y_2$ | 12.9 | 512.8 | (*37*) |
| $Fe_{36}Cr_{23}Mo_{18}C_{15}B_6Y_2$ | 13.1 | 625.0 | (*37*) |
| $Fe_{50}Cr_{15}Mo_{14}C_{15}B_6$ | 10.7 | 4.4 | (*131*) |
| $Fe_{49}Cr_{15}Mo_{14}Er_1C_{15}B_6$ | 11.2 | 5.0 | (*131*) |
| $Fe_{48}Cr_{15}Mo_{14}Er_2C_{15}B_6$ | 12.1 | 5.57 | (*131*) |
| $Fe_{41}Co_7Cr_{15}Mo_{14}C_{15}B_6Y_2$ | 12.0 | 47.0 | (*132*) |
| $Zr_{46}Cu_{37.6}Ag_{8.4}Al_8$ | 5.4 | 13.0 | (*133*) |
| $Zr_{51.9}Cu_{23.3}Ni_{10.5}Al_{4.3}$ | 5.4 | 7.1 | (*133*) |
| $Zr_{51}Ti_5Ni_{10}Cu_{25}Al_9$ | 5.3 | 5.3 | (*133*) |
| $Zr_{61}Ti_2Al_{12}Cu_{25}$ | 4.8 | 4.3 | (*132*) |
| $Zr_{55}Al_{10}Ni_5Cu_{30}$ | 5.0 | 5.5 | (*132*) |
| $Zr_{53}Al_{16}Co_{23.25}Ag_{7.75}$ | 5.5 | 5.9 | (*132*) |
| $Zr_{48}Cu_{45}Al_7$ | 5.2 | 9.6 | (*134*) |
| $Zr_{48}Cu_{43}Al_7Ag_2$ | 5.5 | 12.9 | (*134*) |
| $Zr_{48}Cu_{40}Al_7Ag_5$ | 5.7 | 21.1 | (*134*) |
| $Zr_{48}Cu_{37}Al_7Ag_8$ | 6.1 | 25.5 | (*134*) |
| $Zr_{53}Al_{16}Co_{31}$ | 5.4 | 6.2 | (*135*) |
| $Zr_{53}Al_{16}Co_{26}Pd_5$ | 5.6 | 6.8 | (*135*) |
| $Zr_{53}Al_{16}Co_{26}Au_5$ | 5.6 | 7.4 | (*135*) |
| $Zr_{53}Al_{16}Co_{26}Pt_5$ | 5.5 | 7.0 | (*135*) |
| $Hf_{51}Cu_{27.75}Ni_{9.25}Al_{12}$ | 6.0 | 11.0 | (*136*) |
| $Ti_{40}Zr_{25}Ni_{12}Cu_3Be_{20}$ | 5.2 | 3.6 | (*133*) |
| $Ti_{40}Zr_{10}Cu_{38}Pd_{12}$ | 7.4 | 13.2 | (*132*) |
| $Mg_{65}Zn_{30}Ca_5$ | 2.4 | 2.4 | (*132*) |
| $Mg_{56.5}Cu_{27}Ag_5Dy_{11.5}$ | 2.9 | 2.6 | (*132*) |

**Table S3.** Raw-material cost comparison of high-temperature BMGs with glass transition temperatures ($T_g$) over 900 K. The raw-material cost data in this study were obtained from CBC Metal Website (https://www.cbcie.com/)

| Composition | Raw material cost ($/kg) | $T_g$ (K) | Ref. |
| --- | --- | --- | --- |
| $W_{46}Co_{31}Ta_5B_{18}$ | 357.06 | 1197 | This work |
| $W_{44}Co_{33}Ta_5B_{18}$ | 355.6 | 1182 | This work |
| $W_{42}Co_{35}Ta_5B_{18}$ | 354.08 | 1168 | This work |
| $W_{40}Co_{37}Ta_5B_{18}$ | 352.48 | 1160 | This work |
| $W_{38}Co_{41}Ta_5B_{16}$ | 342.5 | 1102 | This work |
| $W_{34.5}Co_{46.5}Ta_5B_{14}$ | 330.57 | 1077 | This work |
| $Ir_{35}Ni_{25}Ta_{40}$ | 116604.39 | 1162 | (*5*) |
| $Ir_{35}Ni_{20}Ta_{40}B_5$ | 118451.36 | 1147 | (*5*) |
| $Ir_{25}Ni_{35}Ta_{40}$ | 91310.16 | 1080 | (*5*) |
| $Ir_{33}Ni_2Ta_{39}$ | 112800.6 | 1140 | (*5*) |
| $Ir_{29.8}Ta_{34.6}Ni_{29.3}Nb_{6.3}$ | 107202.3 | 1100 | (*102*) |
| $Re_{28}Co_{41}Ta_8B_{23}$ | 3908 | 1001 | (*8*) |
| $Re_{29}Co_{38}Ta_9B_{24}$ | 4191 | 1043 | (*8*) |
| $Re_{30}Co_{35}Ta_{10}B_{25}$ | 4259.6 | 1064 | (*8*) |
| $Re_{31}Co_{32}Ta_{11}B_{26}$ | 4325.8 | 1094 | (*8*) |
| $Re_{32}Co_{29}Ta_{12}B_{27}$ | 4389 | 1113 | (*8*) |
| $Mo_{53}Co_{31}B_{16}$ | 143.91 | 1048 | (*6*) |
| $Mo_{51}Co_{34}B_{15}$ | 139.47 | 1044 | (*6*) |
| $Mo_{50}Co_{32}B_{18}$ | 154.15 | 1038 | (*6*) |
| $Mo_{48}Co_{35}B_{17}$ | 149.62 | 1021 | (*6*) |
| $(Os_{0.5}Co_{0.5})_{56}Ta_{10}B_{34}$ | 11921.03 | 1005 | (*7*) |
| $(Os_{0.5}Co_{0.5})_{54}Ta_{10}B_{36}$ | 11805.7 | 1010 | (*7*) |
| $(Os_{0.5}Co_{0.5})_{52}Ta_{10}B_{38}$ | 11684.34 | 1016 | (*7*) |
| $(Os_{0.5}Co_{0.5})_{50}Ta_{10}B_{40}$ | 11556.46 | 1022 | (*7*) |
| $(Os_{0.5}Co_{0.5})_{56}Ta_6B_{38}$ | 12816.52 | 983 | (*7*) |
| $(Os_{0.5}Co_{0.5})_{54}Ta_8B_{38}$ | 12243 | 998 | (*7*) |
| $(Os_{0.5}Co_{0.5})_{50}Ta_{12}B_{38}$ | 11139.98 | 1028 | (*7*) |
| $Co_{60}Ta_5B_{35}$ | 434.09 | 930 | (*106*) |
| $Co_{59}Ta_6B_{35}$ | 455.34 | 934 | (*106*) |
| $Co_{58}Ta_7B_{35}$ | 475.57 | 945 | (*106*) |
| $Co_{57}Ta_8B_{35}$ | 494.84 | 951 | (*106*) |
| $Co_{56}Ta_9B_{35}$ | 513.23 | 961 | (*106*) |
| $Co_{55}Ta_{10}B_{35}$ | 530.79 | 975 | (*106*) |
| $Co_{59}W_{26}B_{15}$ | 254.23 | 928 | (*137*) |
| $Co_{56}W_{28}B_{16}$ | 263.6 | 942 | (*137*) |
| $Co_{54}W_{27}B_{19}$ | 275.34 | 975 | (*137*) |
| $Co_{61}Nb_8B_{31}$ | 266.06 | 913 | (*138*) |

**Continuation of Table S3**

| | | | |
|---|---|---|---|
| $Co_{60}Nb_{8}B_{32}$ | 274.58 | 923 | (*138*) |
| $Cr_{29.4}Fe_{29.4}Mo_{14.7}C_{14.7}B_{9.8}Y_{2}$ | 133.35 | 936 | (*104*) |
| $Cr_{36.75}Fe_{22.05}Mo_{14.7}C_{14.7}B_{9.8}Y_{2}$ | 143.34 | 971 | (*104*) |
| $Cr_{44.1}Fe_{14.7}Mo_{14.7}C_{14.7}B_{9.8}Y_{2}$ | 153.21 | 1000 | (*104*) |
| $Fe_{67}Mo_{5}Y_{6}B_{22}$ | 252.86 | 902 | (*139*) |
| $Fe_{68}Mo_{4}Y_{6}B_{22}$ | 254.92 | 907 | (*139*) |
| $Fe_{69}Mo_{3}Y_{6}B_{22}$ | 257.01 | 908 | (*139*) |
| $Ta_{42}Ni_{40}Co_{18}$ | 627.48 | 983 | (*68*) |
| $Fe_{70}Mo_{2}Y_{6}B_{22}$ | 259.14 | 915 | (*139*) |
| $Fe_{71}Mo_{1}Y_{6}B_{22}$ | 261.3 | 920 | (*139*) |
| $Ni_{59}Ta_{41}$ | 627.48 | 993 | (*68*) |
| $Ni_{60}Ta_{40}$ | 615.99 | 993 | (*140*) |
| $Ni_{61}Ta_{39}$ | 608.08 | 993 | (*140*) |
| $Ni_{62}Ta_{38}$ | 599.99 | 993 | (*140*) |
| $Ni_{59}Nb_{39.5}P_{1.5}$ | 63.63 | 907 | (*140*) |
| $Ni_{59.2}Nb_{38.8}P_{2}$ | 63.06 | 914 | (*140*) |
| $Ni_{59.3}Nb_{38.2}P_{2.5}$ | 62.58 | 913 | (*140*) |
| $Ni_{59.5}Nb_{37.5}P_{3}$ | 62 | 914 | (*140*) |
| $Ni_{59.7}Nb_{36.8}P_{3.5}$ | 61.41 | 905 | (*140*) |
| $Ni_{59.2}Nb_{37.8}Ta_{1}P_{2}$ | 83.32 | 913 | (*140*) |
| $Ni_{59.2}Nb_{35.8}Ta_{3}P_{2}$ | 122.39 | 914 | (*140*) |
| $Ni_{59.2}Nb_{33.8}Ta_{5}P_{2}$ | 159.64 | 917 | (*140*) |
| $Ni_{59.2}Nb_{31.8}Ta_{7}P_{2}$ | 195.21 | 927 | (*140*) |
| $Ni_{59.2}Nb_{29.8}Ta_{9}P_{2}$ | 229.19 | 933 | (*140*) |
| $Ni_{59.2}Nb_{27.8}Ta_{11}P_{2}$ | 261.7 | 934 | (*140*) |
| $Ni_{59.2}Nb_{25.8}Ta_{13}P_{2}$ | 292.83 | 939 | (*140*) |
| $Ni_{59.2}Nb_{23.8}Ta_{15}P_{2}$ | 322.66 | 941 | (*140*) |
| $Ni_{59.2}Nb_{18.8}Ta_{20}P_{2}$ | 392.07 | 948 | (*140*) |
| $Ni_{59.2}Nb_{13.8}Ta_{25}P_{2}$ | 454.95 | 959 | (*140*) |
| $Ni_{59.2}Nb_{8.8}Ta_{30}P_{2}$ | 512.16 | 972 | (*140*) |
| $Ni_{59.2}Ta_{38.8}P_{2}$ | 601.27 | 989 | (*140*) |

**Table S4.** Temperature-dependent Vickers hardness (Hv) of the W44 BMG compared with other representative high-temperature structural alloys.

| Material | T (K) | Hv (GPa) | Ref. |
| --- | --- | --- | --- |
| $W_{44}Co_{33}Ta_5B_{18}$ | 298 | 16.62 | This work |
| | 473 | 16.12 | |
| | 673 | 15.49 | |
| | 873 | 14.51 | |
| | 973 | 14.21 | |
| | 1073 | 13.89 | |
| | 1123 | 13.39 | |
| | 1173 | 12.33 | |
| $Fe_{48}Mo_{14}Cr_{15}Y_2C_{15}B_6$ BMG | 298 | 11.78 | (*141*) |
| | 380 | 11.75 | |
| | 420 | 11.95 | |
| | 483 | 10.79 | |
| | 570 | 10.54 | |
| | 673 | 9.51 | |
| | 723 | 7.66 | |
| | 773 | 3.96 | |
| | 798 | 1.30 | |
| Ir-20Co-10Al-10W | 298 | 8.91 | (*38*) |
| | 373 | 8.47 | |
| | 473 | 7.63 | |
| | 573 | 7.61 | |
| | 673 | 7.12 | |
| | 773 | 7.03 | |
| | 873 | 6.67 | |
| | 973 | 6.02 | |
| | 1073 | 5.97 | |
| | 1173 | 5.96 | |
| | 1273 | 5.44 | |
| WMoNbTa | 298 | 4.94 | (*42*) |
| | 473 | 4.02 | |
| | 673 | 4.06 | |
| | 873 | 3.33 | |
| | 1173 | 3.29 | |
| Inconel 718 | 298 | 2.43 | (*142*) |
| | 573 | 2.26 | |
| | 673 | 2.11 | |

**Continuation of Table S4**

| | | | |
|---|---|---|---|
| Inconel 718 | 773 | 2.07 | (*142*) |
| | 873 | 2.11 | |
| | 973 | 2.40 | |
| | 1073 | 2.55 | |
| | 1173 | 1.83 | |
| | 1273 | 1.22 | |
| Tribaloy T 800 | 298 | 7.04 | (*142*) |
| | 698 | 6.47 | |
| | 813 | 6.07 | |
| | 923 | 4.75 | |
| | 1033 | 3.07 | |
| $Co_{1.5}CrFeNi_{1.5}Ti_{0.5}$ | 298 | 5.14 | (*41*) |
| | 773 | 4.36 | |
| | 973 | 4.06 | |
| | 1073 | 3.83 | |
| | 1173 | 3.40 | |
| | 1273 | 2.64 | |
| Co-8.8Al-9.8W-2Ta | 298 | 4.54 | (*38*) |
| | 373 | 4.48 | |
| | 473 | 4.30 | |
| | 573 | 3.87 | |
| | 673 | 3.79 | |
| | 773 | 3.74 | |
| | 873 | 3.59 | |
| | 973 | 3.63 | |
| | 1073 | 3.80 | |
| | 1173 | 3.13 | |
| | 1273 | 2.57 | |
| Waspaloy | 298 | 3.86 | (*38*) |
| | 373 | 3.76 | |
| | 473 | 3.68 | |
| | 573 | 3.53 | |
| | 673 | 3.46 | |
| | 773 | 3.47 | |
| | 873 | 3.38 | |
| | 973 | 3.34 | |
| | 1073 | 3.06 | |
| | 1173 | 2.45 | |
| | 1273 | 1.91 | |

**Table S5.** Wear resistance ($R_w$) of the W44 BMG compared with other state-of-the-art wear-resistant alloys at different temperatures.

| Material | T (K) | $R_w$ ($10^{12}$ Pa) | Ref. |
| --- | --- | --- | --- |
| $W_{44}Co_{33}Ta_5B_{18}$ | 298 | 3215.4 | This work |
| | 673 | 714.8 | |
| | 873 | 134.8 | |
| | 1073 | 113.4 | |
| $Ir_{29.8}Ta_{34.6}Ni_{29.3}Nb_{6.3}$ BMG | 298 | 377.3 | (*102*) |
| | 473 | 133.0 | |
| | 673 | 94.4 | |
| | 873 | 47.6 | |
| | 1023 | 141.2 | |
| $AlCoCrFeNi_{2.1}$ HEA | 298 | 11.1 | (*143*) |
| | 473 | 7.9 | |
| | 673 | 8.2 | |
| | 873 | 7.5 | |
| | 1073 | 7.3 | |
| $Ti_{48}Al_{48}Cr_2Nb_2$ | 298 | 5.0 | (*144*) |
| | 473 | 4.0 | |
| | 673 | 3.3 | |
| | 873 | 2.9 | |
| SiC-30%WC | 298 | 319.5 | (*43*) |
| | 773 | 86.2 | |
| WMoNbTa | 298 | 18.2 | (*145*) |
| | 873 | 19.6 | |
| | 1073 | 48.5 | |
| Co-15Cr-7W | 298 | 57.1 | (*146*) |
| | 473 | 25.4 | |
| | 673 | 23.1 | |
| | 873 | 15.0 | |
| | 1073 | 29.9 | |
| GCr 15 | 298 | 80.0 | (*147*) |
| | 373 | 20.0 | |
| | 473 | 2.6 | |
| | 573 | 1.7 | |
| | 673 | 1.3 | |
| | 773 | 1.0 | |
| | 873 | 0.7 | |

**Table S6.** Glass transition temperature ($T_g$) and reduced glass transition temperature ($T_{rg}$) of different BMGs systems.

| Composition | $T_g$ (K) | $T_{rg}$ | Ref. |
| --- | --- | --- | --- |
| $W_{34.5}Co_{46.5}Ta_5B_{14}$ | 1077 | 0.586 | This work |
| $W_{38}Co_{41}Ta_5B_{16}$ | 1102 | 0.602 | This work |
| $W_{40}Co_{37}Ta_5B_{18}$ | 1160 | 0.636 | This work |
| $W_{42}Co_{35}Ta_5B_{18}$ | 1168 | 0.639 | This work |
| $W_{44}Co_{33}Ta_5B_{18}$ | 1182 | 0.648 | This work |
| $W_{46}Co_{31}Ta_5B_{18}$ | 1197 | 0.654 | This work |
| $Fe_{71}Mo_5P_{12}C_{10}B_2$ | 701 | 0.558 | (*148*) |
| $Fe_{69}Cr_2Mo_5P_{12}C_{10}B_2$ | 710 | 0.561 | (*148*) |
| $Fe_{69}Mo_7P_{12}C_{10}B_2$ | 716 | 0.567 | (*148*) |
| $Fe_{66}Mo_{10}P_{12}C_{10}B_2$ | 721 | 0.569 | (*148*) |
| $Fe_{64}Cr_3Mo_10P_{10}C_{10}B_3$ | 729 | 0.566 | (*148*) |
| $Fe_{63}Cr_3Mo_{10}P_{12}C_{10}B_2$ | 735 | 0.576 | (*148*) |
| $Fe_{63}Cr_3Mo_{12}P_{10}C_7B_5$ | 747 | 0.575 | (*148*) |
| $Fe_{65}Cr_2Mo_9P_{10}C_8B_6$ | 756 | 0.587 | (*148*) |
| $Fe_{77}Al_3P_{11}C_9$ | 707 | 0.563 | (*149*) |
| $Fe_{77}Al_3P_{10}C_9B_1$ | 709 | 0.569 | (*149*) |
| $Fe_{77}Al_3P_9C_9B_2$ | 712 | 0.577 | (*149*) |
| $Fe_{77}Al_3P_8C_9B_3$ | 716 | 0.576 | (*149*) |
| $Fe_{77}Al_3P_7C_9B_4$ | 719 | 0.561 | (*149*) |
| $Fe_{77}Al_3P_6C_9B_5$ | 729 | 0.560 | (*149*) |
| $Fe_{40}Ni_{35}P_{10}C_{10}B_5$ | 643 | 0.527 | (*150*) |
| $Fe_{40}Co_{35}P_{10}C_{10}B_5$ | 704 | 0.556 | (*150*) |
| $Fe_{40}Co_{20}Ni_{15}P_{10}C_{10}B_5$ | 675 | 0.538 | (*150*) |
| $Fe_{71}Mo_5P_{12}C_{10}B_2$ | 731 | 0.58 | (*151*) |
| $(Fe_{0.9}Ni_{0.1})_{71}Mo_5P_{12}C_{10}B_2$ | 720 | 0.57 | (*151*) |
| $(Fe_{0.8}Ni_{0.2})_{71}Mo_5P_{12}C_{10}B_2$ | 707 | 0.58 | (*151*) |
| $Fe_{71.7}B_{16.7}Si_{8.3}Zr_{3.3}$ | 866 | 0.582 | (*109*) |
| $Fe_{66.7}Co_5B_{16.7}Si_{8.3}Zr_{3.3}$ | 862 | 0.586 | (*109*) |
| $Fe_{61.7}Co_{10}B_{16.7}Si_{8.3}Zr_{3.3}$ | 857 | 0.592 | (*109*) |
| $Fe_{56.7}Co_{15}B_{16.7}Si_{8.3}Zr_{3.3}$ | 853 | 0.595 | (*109*) |
| $Fe_{51.7}Co_{20}B_{16.7}Si_{8.3}Zr_{3.3}$ | 839 | 0.593 | (*109*) |
| $Fe_{72.5}B_{16.7}Si_{8.3}Hf_{2.5}$ | 850 | 0.575 | (*109*) |
| $Fe_{67.5}Co_5B_{16.7}Si_{8.3}Hf_{2.5}$ | 865 | 0.592 | (*109*) |
| $Fe_{62.5}Co_{10}B_{16.7}Si_{8.3}Hf_{2.5}$ | 861 | 0.592 | (*109*) |
| $Fe_{57.5}Co_{15}B_{16.7}Si_{8.3}Hf_{2.5}$ | 856 | 0.595 | (*109*) |
| $Fe_{52.5}Co_{20}B_{16.7}Si_{8.3}Hf_{2.5}$ | 853 | 0.598 | (*109*) |
| $Fe_{47.5}Co_{25}B_{16.7}Si_{8.3}Hf_{2.5}$ | 840 | 0.590 | (*109*) |
| $Fe_{70}Mo_{10}P_{10}C_{7.5}B_{2.5}$ | 737 | 0.59 | (*152*) |
| $Fe_{72}Mo_8P_{10}C_{7.5}B_{2.5}$ | 726 | 0.58 | (*152*) |

**Continuation of Table S6**

| | | | |
| --- | --- | --- | --- |
| $Fe_{74}Mo_6P_{10}C_{7.5}B_{2.5}$ | 711 | 0.57 | (*152*) |
| $Fe_{75}Mo_5P_{10}C_{7.5}B_{2.5}$ | 708 | 0.56 | (*152*) |
| $Fe_{72}Y_6B_{22}$ | 898 | 0.633 | (*139*) |
| $Fe_{71}Ni_1Y_6B_{22}$ | 883 | 0.586 | (*139*) |
| $Fe_{70}Ni_2Y_6B_{22}$ | 880 | 0.583 | (*139*) |
| $Fe_{69}Ni_3Y_6B_{22}$ | 874 | 0.582 | (*139*) |
| $Fe_{68}Ni_4Y_6B_{22}$ | 872 | 0.593 | (*139*) |
| $Fe_{67}Ni_5Y_6B_{22}$ | 866 | 0.590 | (*139*) |
| $Fe_{70}Co_2Y_6B_{22}$ | 898 | 0.632 | (*139*) |
| $Fe_{68}Co_4Y_6B_{22}$ | 896 | 0.634 | (*139*) |
| $Fe_{66}Co_6Y_6B_{22}$ | 887 | 0.588 | (*139*) |
| $Fe_{64}Co_8Y_6B_{22}$ | 884 | 0.587 | (*139*) |
| $Fe_{62}Co_{10}Y_6B_{22}$ | 885 | 0.589 | (*139*) |
| $Fe_{60}Co_{12}Y_6B_{22}$ | 881 | 0.588 | (*139*) |
| $Fe_{58}Co_{14}Y_6B_{22}$ | 880 | 0.593 | (*139*) |
| $Fe_{56}Co_{16}Y_6B_{22}$ | 882 | 0.590 | (*139*) |
| $Fe_{71}Mo_1Y_6B_{22}$ | 902 | 0.595 | (*139*) |
| $Fe_{70}Mo_2Y_6B_{22}$ | 907 | 0.601 | (*139*) |
| $Fe_{69}Mo_3Y_6B_{22}$ | 908 | 0.61 | (*139*) |
| $Fe_{68}Mo_4Y_6B_{22}$ | 915 | 0.615 | (*139*) |
| $Fe_{67}Mo_5Y_6B_{22}$ | 920 | 0.62 | (*139*) |
| $Fe_{72}Nb_6B_{22}$ | 825 | 0.548 | (*153*) |
| $Fe_{71}Nb_6B_{23}$ | 831 | 0.551 | (*153*) |
| $Fe_{70}Nb_6B_{24}$ | 839 | 0.548 | (*153*) |
| $Fe_{69}Nb_6B_{25}$ | 844 | 0.547 | (*153*) |
| $Fe_{81}Zr_4B_{15}$ | 795 | 0.52 | (*153*) |
| $Fe_{78}Zr_5B_{17}$ | 806 | 0.534 | (*153*) |
| $Fe_{77}Zr_4B_{19}$ | 801 | 0.538 | (*153*) |
| $Fe_{71}Zr_6B_{23}$ | 818 | 0.563 | (*153*) |
| $Fe_{71}(Nb_{0.8}Zr_{0.2})_6B_{23}$ | 825 | 0.549 | (*153*) |
| $Fe_{76}(Nb_{0.6}Zr_{0.4})_6B_{18}$ | 801 | 0.541 | (*153*) |
| $Fe_{75}(Nb_{0.6}Zr_{0.4})_6B_{19}$ | 809 | 0.552 | (*153*) |
| $Fe_{74}(Nb_{0.6}Zr_{0.4})_6B_{20}$ | 809 | 0.557 | (*153*) |
| $Fe_{73}(Nb_{0.6}Zr_{0.4})_6B_{21}$ | 815 | 0.564 | (*153*) |
| $Fe_{72}(Nb_{0.6}Zr_{0.4})_6B_{22}$ | 816 | 0.566 | (*153*) |
| $Fe_{71}(Nb_{0.6}Zr_{0.4})_6B_{23}$ | 833 | 0.571 | (*153*) |
| $Fe_{70}(Nb_{0.6}Zr_{0.4})_6B_{24}$ | 831 | 0.561 | (*153*) |
| $Ni_{58.8}Nb_{40.2}P_1$ | 892 | 0.6 | (*140*) |
| $Ni_{59}Nb_{39.5}P_{1.5}$ | 907 | 0.601 | (*140*) |
| $Ni_{59.2}Nb_{38.8}P_2$ | 914 | 0.603 | (*140*) |
| $Ni_{59.3}Nb_{38.2}P_{2.5}$ | 913 | 0.598 | (*140*) |
| $Ni_{59.5}Nb_{37.5}P_3$ | 914 | 0.594 | (*140*) |

**Continuation of Table S6**

| | | | |
| --- | --- | --- | --- |
| $Ni_{59.7}Nb_{36.8}P_{3.5}$ | 905 | 0.585 | (*140*) |
| $Ni_{59.2}Nb_{37.8}Ta_{1}P_{2}$ | 913 | 0.602 | (*140*) |
| $Ni_{59.2}Nb_{35.8}Ta_{3}P_{2}$ | 914 | 0.601 | (*140*) |
| $Ni_{59.2}Nb_{33.8}Ta_{5}P_{2}$ | 917 | 0.601 | (*140*) |
| $Ni_{59.2}Nb_{31.8}Ta_{7}P_{2}$ | 927 | 0.602 | (*140*) |
| $Ni_{59.2}Nb_{29.8}Ta_{9}P_{2}$ | 933 | 0.604 | (*140*) |
| $Ni_{59.2}Nb_{27.8}Ta_{11}P_{2}$ | 934 | 0.601 | (*140*) |
| $Ni_{59.2}Nb_{25.8}Ta_{13}P_{2}$ | 939 | 0.603 | (*140*) |
| $Ni_{59.2}Nb_{23.8}Ta_{15}P_{2}$ | 941 | 0.601 | (*140*) |
| $Ni_{59.2}Nb_{18.8}Ta_{20}P_{2}$ | 948 | 0.6 | (*140*) |
| $Ni_{59.2}Nb_{13.8}Ta_{25}P_{2}$ | 959 | 0.596 | (*140*) |
| $Ni_{59.2}Nb_{8.8}Ta_{30}P_{2}$ | 972 | 0.592 | (*140*) |
| $Ni_{59.2}Ta_{38.8}P_{2}$ | 989 | 0.587 | (*140*) |
| $Ni_{60}Pd_{20}P_{18}Si_{1}B_{1}$ | 604 | 0.647 | (*154*) |
| $Ni_{60}Pd_{20}P_{17}Si_{2}B_{1}$ | 606 | 0.652 | (*154*) |
| $Ni_{60}Pd_{20}P_{15}Si_{2}B_{3}$ | 611 | 0.660 | (*154*) |
| $Ni_{60}Pd_{20}P_{14}Si_{2}B_{4}$ | 612 | 0.650 | (*154*) |
| $Ni_{60}Pd_{20}P_{13}Si_{2}B_{5}$ | 622 | 0.67 | (*154*) |
| $Ni_{59}Zr_{20}Ti_{16}Si_{2}Sn_{3}$ | 821 | 0.645 | (*155*) |
| $Ni_{59}Zr_{17}Ti_{16}Si_{2}Sn_{3}Nb_{3}$ | 823 | 0.640 | (*155*) |
| $Ni_{59}Zr_{15}Ti_{16}Si_{2}Sn_{3}Nb_{5}$ | 831 | 0.642 | (*155*) |
| $Ni_{59}Zr_{13}Ti_{16}Si_{2}Sn_{3}Nb_{7}$ | 836 | 0.646 | (*155*) |
| $Ni_{59}Zr_{11}Ti_{16}Si_{2}Sn_{3}Nb_{9}$ | 842 | 0.650 | (*155*) |
| $Ni_{69}Cr_{8.5}Nb_{3}P_{18}B_{1.5}$ | 664 | 0.585 | (*156*) |
| $Ni_{69}Cr_{8.5}Nb_{3}P_{17.5}B_{2}$ | 667 | 0.588 | (*156*) |
| $Ni_{69}Cr_{8.5}Nb_{3}P_{16.5}B_{3}$ | 668 | 0.589 | (*156*) |
| $Ni_{69}Cr_{8.5}Nb_{3}P_{15.5}B_{4}$ | 668 | 0.563 | (*156*) |
| $Ni_{69}C_{r8.5}Nb_{3}P_{14.5}B_{5}$ | 668 | 0.551 | (*156*) |
| $Ni_{69}Cr_{8.5}Nb_{3}P_{13.5}B_{6}$ | 671 | 0.522 | (*156*) |
| $Ni_{59}Zr_{20}Ti_{16}Si_{5}$ | 830 | 0.636 | (*157*) |
| $Ni_{59}Zr_{20}Ti_{16}Si_{2}Sn_{3}$ | 821 | 0.645 | (*157*) |
| $Ni_{59}Zr_{20}Ti_{16}Sn_{5}$ | 819 | 0.636 | (*157*) |
| $Ni_{62.25}Nb_{30.75}Zr_{5}Sn_{2}$ | 853 | 0.584 | (*158*) |
| $Ni_{62.25}Nb_{30.75}Zr_{5}Y_{2}$ | 872 | 0.604 | (*158*) |
| $Ni_{60.25}Nb_{32.75}Zr_{5}Fe_{2}$ | 883 | 0.604 | (*158*) |
| $Ni_{60.25}Nb_{32.75}Zr_{5}Co_{2}$ | 875 | 0.592 | (*158*) |
| $Ni_{58.25}Nb_{32.75}Zr_{5}Fe_{4}$ | 885 | 0.606 | (*158*) |
| $Ni_{62.25}Nb_{28.75}Zr_{5}Ta_{4}$ | 890 | 0.612 | (*158*) |
| $Ni_{62}Nb_{33}Zr_{5}$ | 877 | 0.589 | (*158*) |
| $Ni_{59}Nb_{33}Zr_{5}Co_{3}$ | 870 | 0.586 | (*158*) |
| $Ni_{57}Nb_{33}Zr_{5}Co_{5}$ | 866 | 0.584 | (*158*) |
| $Ni_{55}Nb_{33}Zr_{5}Co_{7}$ | 876 | 0.591 | (*158*) |

**Continuation of Table S6**

| | | | |
|---|---|---|---|
| $Ni_{52}Nb_{33}Zr_{5}Co_{10}$ | 873 | 0.587 | (*158*) |
| $Ti_{41}Zr_{25}Be_{29}Al_{5}$ | 619 | 0.542 | (*159*) |
| $(Ti_{41}Zr_{25}Be_{29}Al_{5})_{98}Cu_{2}$ | 627 | 0.535 | (*159*) |
| $(Ti_{41}Zr_{25}Be_{29}Al_{5})_{95}Cu_{5}$ | 621 | 0.556 | (*159*) |
| $(Ti_{41}Zr_{25}Be_{29}Al_{5})_{93}Cu_{7}$ | 627 | 0.573 | (*159*) |
| $(Ti_{41}Zr_{25}Be_{29}Al_{5})_{91}Cu_{9}$ | 637 | 0.590 | (*159*) |
| $(Ti_{41}Zr_{25}Be_{29}Al_{5})_{89}Cu_{11}$ | 628 | 0.589 | (*159*) |
| $Ti_{40}Zr_{10}Cu_{36}Pd_{14}$ | 669 | 0.562 | (*116*) |
| $Ti_{40}Zr_{10}Cu_{34}Pd_{14}Ga_{2}$ | 667 | 0.555 | (*116*) |
| $Ti_{40}Zr_{10}Cu_{32}Pd_{14}Ga_{4}$ | 670 | 0.558 | (*116*) |
| $Ti_{40}Zr_{10}Cu_{28}Pd_{14}Ga_{8}$ | 680 | 0.574 | (*116*) |
| $Ti_{40}Zr_{10}Cu_{26}Pd_{14}Ga_{10}$ | 710 | 0.569 | (*116*) |
| $Ti_{45}Zr_{20}Be_{35}$ | 597 | 0.531 | (*117*) |
| $Ti_{40}Zr_{25}Be_{35}$ | 598 | 0.532 | (*117*) |
| $Ti_{45}Zr_{20}Be_{30}Cr_{5}$ | 602 | 0.530 | (*117*) |
| $Ti_{40}Zr_{25}Be_{30}Cr_{5}$ | 599 | 0.544 | (*117*) |
| $Ti_{30}Zr_{35}Be_{35}$ | 595 | 0.495 | (*117*) |
| $Ti_{48}Ni_{32}Cu_{8}S_{i8}Sn_{4}$ | 738 | 0.55 | (*160*) |
| $Ti_{48}Ni_{30}Cu_{10}Si_{8}Sn_{4}$ | 795 | 0.61 | (*160*) |
| $Ti_{51}Ni_{29}Cu_{8}Si_{8}Sn_{4}$ | 765 | 0.56 | (*160*) |
| $Ti_{49}Ni_{34}Cu_{5}Si_{8}Sn_{4}$ | 792 | 0.58 | (*160*) |
| $Ti_{48}Ni_{36}Cu_{2}Si_{10}Sn_{4}$ | 810 | 0.58 | (*160*) |
| $Ti_{47}Ni_{34}Cu_{5}Si_{10}Sn_{4}$ | 837 | 0.61 | (*160*) |
| $Ti_{48}Ni_{35}Cu_{5}Si_{8}Sn_{4}$ | 807 | 0.59 | (*160*) |
| $Ti_{52}Ni_{31}Cu_{5}Si_{8}Sn_{4}$ | 788 | 0.57 | (*160*) |
| $Ti_{47}Ni_{32}Cu_{7}Si_{10}Sn_{4}$ | 825 | 0.60 | (*160*) |
| $Ti_{49}Ni_{32}Cu_{7}Si_{8}Sn_{4}$ | 800 | 0.58 | (*160*) |
| $Ti_{53}Ni_{26}Cu_{9}Si_{8}Sn_{4}$ | 786 | 0.57 | (*160*) |
| $Ti_{55}Ni_{28}Cu_{5}Si_{8}Sn_{4}$ | 771 | 0.56 | (*160*) |
| $Ti_{66}Ni_{15}Cu_{9}Si_{4}Sn_{6}$ | 765 | 0.55 | (*160*) |
| $Ti_{56}Ni_{24}Cu_{8}Si_{8}Sn_{4}$ | 772 | 0.56 | (*160*) |
| $Ti_{53}Ni_{31}Cu_{8}Si_{4}Sn_{4}$ | 756 | 0.55 | (*160*) |
| $Ti_{58}Ni_{27}Cu_{4}Si_{6}Sn_{4}$ | 750 | 0.55 | (*160*) |
| $Ti_{63}Ni_{20}Cu_{7}Si_{4}Sn_{6}$ | 725 | 0.54 | (*160*) |
| $Ti_{60}Ni_{24}Cu_{8}Si_{4}Sn_{4}$ | 722 | 0.54 | (*160*) |
| $Ti_{65}Be_{18}Cu_{9}Ni_{8}$ | 635 | 0.558 | (*161*) |
| $Ti_{60}Zr_{5}Be_{18}Cu_{9}Ni_{8}$ | 638 | 0.588 | (*161*) |
| $Ti_{55}Zr_{10}Be_{18}Cu_{9}Ni_{8}$ | 629 | 0.621 | (*161*) |
| $Ti_{50}Zr_{15}Be_{18}Cu_{9}Ni_{8}$ | 622 | 0.616 | (*161*) |
| $Pd_{78}Si_{17}Cu_{5}$ | 635 | 0.578 | (*122*) |
| $Pd_{78}Si_{17}Ag_{5}$ | 636 | 0.575 | (*122*) |
| $Pd_{73}Si_{17}Ag_{5}Cu_{5}$ | 637 | 0.542 | (*122*) |

**Continuation of Table S6**

| | | | |
|---|---|---|---|
| $Pd_{75}Si_{17}Ag_5Cu_3$ | 625 | 0.588 | (*122*) |
| $Pd_{75}Si_{17}Ag_3Cu_5$ | 633 | 0.551 | (*122*) |
| $Pd_{77}Si_{15}Ag_3Cu_5$ | 619 | 0.590 | (*122*) |
| $Pd_{75}Si_{15}Ag_5Cu_5$ | 620 | 0.600 | (*122*) |
| $Pd_{75}Si_{15}Ag_3Cu_7$ | 621 | 0.604 | (*122*) |
| $Pd_{36}Ni_{36}S_{28}$ | 423 | 0.580 | (*162*) |
| $Pd_{37}Ni_{37}S_{26}$ | 426 | 0.582 | (*162*) |
| $Pd_{38}Ni_{38}S_{24}$ | 429 | 0.586 | (*162*) |
| $Pd_{31}Ni_{42}S_{27}$ | 430 | 0.569 | (*162*) |
| $Pd_{79}Cu_6Si_{10}P_5$ | 609 | 0.61 | (*163*) |
| $Pd_{79}Cu_5Ag_1Si_{10}P_5$ | 614 | 0.61 | (*163*) |
| $Pd_{79}Cu_4Ag_2Si_{10}P_5$ | 613 | 0.61 | (*163*) |
| $Pd_{79}Cu_3Ag_3Si_{10}P_5$ | 610 | 0.61 | (*163*) |
| $Pd_{79}Cu_2Ag_4Si_{10}P_5$ | 611 | 0.61 | (*163*) |
| $Pd_{79}Cu_1Ag_5Si_{10}P_5$ | 614 | 0.61 | (*163*) |
| $Pd_{79}Ag_6Si_{10}P_5$ | 607 | 0.59 | (*163*) |
| $Ca_{55}Mg_{20}Zn_{25}$ | 383 | 0.546 | (*164*) |
| $Ca_{55}Mg_{25}Zn_{20}$ | 375 | 0.499 | (*164*) |
| $Ca_{60}Mg_{15}Zn_{25}$ | 379 | 0.583 | (*164*) |
| $Ca_{60}Mg_{17.5}Zn_{22.5}$ | 378 | 0.582 | (*164*) |
| $Ca_{60}Mg_{20}Zn_{20}$ | 378 | 0.573 | (*164*) |
| $Ca_{60}Mg_{25}Zn_{15}$ | 377 | 0.507 | (*164*) |
| $Ca_{62.5}Mg_{17.5}Zn_{20}$ | 375 | 0.586 | (*164*) |
| $Ca_{65}Mg_{15}Zn_{20}$ | 375 | 0.595 | (*164*) |
| $Ca_{65}Mg_{15}Al_{20}$ | 463 | 0.597 | (*165*) |
| $Ca_{70}Mg_{15}Al_{15}$ | 420 | 0.545 | (*165*) |
| $Ca_{55}Mg_{18}Al_{20}Zn_7$ | 447 | 0.544 | (*165*) |
| $Ca_{55}Mg_{20}Al_{10}Zn_{15}$ | 403 | 0.521 | (*165*) |
| $Ca_{55}Mg_{20}Al_{15}Zn_{10}$ | 421 | 0.522 | (*165*) |
| $Ca_{55}Mg_{20}Al_{19}Zn_6$ | 448 | 0.601 | (*165*) |
| $Ca_{60}Mg_{15}Al_{10}Zn_{15}$ | 403 | 0.573 | (*165*) |
| $Ca_{60}Mg_{18}Al_{15}Zn_7$ | 431 | 0.576 | (*165*) |
| $Ca_{60}Mg_{20}Al_{10}Zn_{10}$ | 403 | 0.540 | (*165*) |
| $Ca_{50}Mg_{20}Al_{10}Cu_{20}$ | 411 | 0.562 | (*165*) |
| $Ca_{50}Mg_{22.5}Al_5Cu_{22.5}$ | 416 | 0.546 | (*165*) |
| $Ca_{60}Mg_9Al_{11}Cu_{20}$ | 401 | 0.530 | (*165*) |
| $Ca_{60}Mg_{15}Al_{10}Cu_{15}$ | 397 | 0.490 | (*165*) |
| $Ca_{60}Mg_{20}Al_{10}Cu_{10}$ | 408 | 0.499 | (*165*) |
| $Ca_{55}Mg_{18}Al_5Zn_{11}Cu_{11}$ | 392 | 0.499 | (*165*) |
| $Ca_{55}Mg_{18}Al_{10}Zn_{11}Cu_6$ | 401 | 0.480 | (*165*) |
| $Ca_{55}Mg_{18}Al_{15}Zn_6Cu_6$ | 409 | 0.479 | (*165*) |
| $Ca_{60}Mg_{18}Al_{10}Zn_6Cu_6$ | 407 | 0.507 | (*165*) |

**Continuation of Table S6**

| | | | |
|---|---|---|---|
| $Ca_{60}Mg_{18}Al_{15}Zn_3Cu_4$ | 417 | 0.537 | (*165*) |
| $Ca_{40}Mg_{25}Cu_{35}$ | 399 | 0.587 | (*166*) |
| $Ca_{45}Mg_{30}Cu_{25}$ | 401 | 0.559 | (*166*) |
| $Ca_{45}Mg_{25}Cu_{30}$ | 400 | 0.590 | (*166*) |
| $Ca_{47.5}Mg_{22.5}Cu_{30}$ | 399 | 0.593 | (*166*) |
| $Ca_{50}Mg_{30}Cu_{20}$ | 402 | 0.550 | (*166*) |
| $Ca_{50}Mg_{25}Cu_{25}$ | 400 | 0.611 | (*166*) |
| $Ca_{50}Mg_{22.5}Cu_{27.5}$ | 400 | 0.603 | (*166*) |
| $Ca_{50}Mg_{20}Cu_{30}$ | 401 | 0.581 | (*166*) |
| $Ca_{53}Mg_{23}Cu_{24}$ | 406 | 0.620 | (*166*) |
| $Ca_{55}Mg_{25}Cu_{20}$ | 398 | 0.596 | (*166*) |
| $Ca_{55}Mg_{20}Cu_{25}$ | 399 | 0.554 | (*166*) |
| $Ca_{55}Mg_{15}Cu_{30}$ | 397 | 0.562 | (*166*) |
| $Ca_{58}Mg_{18}Cu_{24}$ | 388 | 0.582 | (*166*) |
| $Ca_{60}Mg_{25}Cu_{15}$ | 390 | 0.577 | (*166*) |
| $Ca_{60}Mg_{20}Cu_{20}$ | 387 | 0.571 | (*166*) |
| $Ca_{60}Mg_{15}Cu_{25}$ | 396 | 0.576 | (*166*) |
| $Ca_{60}Mg_{13}Cu_{27}$ | 394 | 0.562 | (*166*) |
| $Ca_{65}Mg_{20}Cu_{15}$ | 386 | 0.568 | (*166*) |
| $Ca_{65}Mg_{15}Cu_{20}$ | 383 | 0.562 | (*166*) |
| $Ca_{65}Mg_{10}Cu_{25}$ | 388 | 0.546 | (*166*) |
| $Ca_{70}Mg_{10}Cu_{20}$ | 385 | 0.540 | (*166*) |
| $Ca_{58}Mg_{18}\ Zn_{12}Cu_{12}$ | 373 | 0.594 | (*167*) |
| $Ca_{55}Mg_{18}\ Zn_{11}Cu_{16}$ | 373 | 0.586 | (*167*) |
| $Ca_{55}Mg_{11}\ Zn_{11}Cu_{23}$ | 379 | 0.529 | (*167*) |
| $Ca_{50}Mg_{10}\ Zn_{15}Cu_{25}$ | 395 | 0.563 | (*167*) |
| $Ir_{35}Ni_{25}Ta_{40}$ | 1162 | 0.689 | (*5*) |
| $Ir_{33}Ni_{28}Ta_{39}$ | 1139 | 0.672 | (*5*) |
| $Ir_{25}Ni_{35}Ta_{40}$ | 1080 | 0.646 | (*5*) |
| $Ir_{35}Ni_{20}Ta_{40}B_5$ | 1147 | 0.682 | (*5*) |
| $Cr_{45}Co_{34}Nb_7B_{14}$ | 849 | 0.574 | (*103*) |
| $Cr_{50}Co_{29}Nb_7B_{14}$ | 860 | 0.567 | (*103*) |
| $Cr_{55}Co_{24}Nb_7B_{14}$ | 864 | 0.543 | (*103*) |
| $Co_{60}Ta_5B_{35}$ | 930 | 0.611 | (*106*) |
| $Co_{59}Ta_6B_{35}$ | 934 | 0.617 | (*106*) |
| $Co_{58}Ta_7B_{35}$ | 945 | 0.626 | (*106*) |
| $Co_{57}Ta_8B_{35}$ | 951 | 0.637 | (*106*) |
| $Co_{56}Ta_9B_{35}$ | 961 | 0.629 | (*106*) |
| $Co_{55}Ta_{10}B_{35}$ | 975 | 0.632 | (*106*) |
| $Co_{62}B_{30}Ta_8$ | 909 | 0.58 | (*107*) |
| $Co_{59.5}B_{32.5}Ta_8$ | 928 | 0.605 | (*107*) |
| $Co_{54.5}B_{37.5}Ta_8$ | 970 | 0.642 | (*107*) |

**Continuation of Table S6**

| | | | |
|---|---|---|---|
| $Co_{52}Ir_{5}Ta_{8}B_{35}$ | 941 | 0.641 | (*168*) |
| $Co_{47}Ir_{10}Ta_{8}B_{35}$ | 929 | 0.636 | (*168*) |
| $Co_{42}Ir_{15}Ta_{8}B_{35}$ | 925 | 0.615 | (*168*) |
| $Co_{55}Ta_{10}B_{33}Si_{2}$ | 920 | 0.665 | (*169*) |
| $Co_{55}Ta_{10}B_{30}Si_{5}$ | 890 | 0.678 | (*169*) |
| $Co_{63}Ta_{10}B_{25}Si_{2}$ | 870 | 0.622 | (*169*) |
| $(Co_{0.8}Fe_{0.2})_{71.5}Y_{3.5}B_{25}$ | 827 | 0.567 | (*170*) |
| $(Co_{0.7}Fe_{0.3})_{71.5}Y_{3.5}B_{25}$ | 826 | 0.661 | (*170*) |
| $(Co_{0.6}Fe_{0.4})_{71.5}Y_{3.5}B_{25}$ | 824 | 0.561 | (*170*) |
| $(Co_{0.7}Fe_{0.3})_{72}Y_{3}B_{25}$ | 822 | 0.555 | (*170*) |
| $(Co_{0.7}Fe_{0.3})_{71}Y_{4}B_{25}$ | 827 | 0.572 | (*170*) |
| $(Co_{0.7}Fe_{0.3})_{70}Y_{5}B_{25}$ | 841 | 0.572 | (*170*) |
| $Co_{59}Ni_{2}Ta_{6}B_{33}$ | 920 | 0.638 | (*171*) |
| $Co_{61}Ni_{2}Ta_{6}B_{31}$ | 901 | 0.651 | (*171*) |
| $Co_{63}Ni_{2}Ta_{6}B_{29}$ | 893 | 0.618 | (*171*) |
| $Co_{71}Mo_{9}P_{14}B_{6}$ | 742 | 0.54 | (*172*) |
| $Co_{69}Mo_{11}P_{14}B_{6}$ | 750 | 0.555 | (*172*) |
| $Co_{56}Ni_{15}Mo_{9}P_{14}B_{6}$ | 708 | 0.539 | (*173*) |
| $Co_{51}Ni_{20}Mo_{9}P_{14}B_{6}$ | 714 | 0.547 | (*173*) |
| $Co_{41}Ni_{30}Mo_{9}P_{14}B_{6}$ | 729 | 0.558 | (*173*) |
| $Co_{60}Fe_{15}B_{15}Si_{7}P_{3}$ | 798 | 0.567 | (*174*) |
| $Co_{55}Fe_{20}B_{15}Si_{7}P_{3}$ | 799 | 0.563 | (*174*) |
| $Co_{50}Fe_{25}B_{15}Si_{7}P_{3}$ | 807 | 0.564 | (*174*) |
| $Co_{45}Fe_{30}B_{15}Si_{7}P_{3}$ | 808 | 0.563 | (*174*) |
| $Co_{40}Fe_{35}B_{15}Si_{7}P_{3}$ | 807 | 0.555 | (*174*) |
| $Co_{41}Fe_{28}Mo_{4}Y_{5}B_{22}$ | 847 | 0.617 | (*175*) |
| $Co_{41.5}Fe_{28}Mo_{4Y4.5}B_{22}$ | 845 | 0.616 | (*175*) |
| $Co_{42}Fe_{28}Mo_{4}Y_{4}B_{22}$ | 843 | 0.62 | (*175*) |
| $Co_{42.5}Fe_{28}Mo_{4}Y_{3.5}B_{22}$ | 843 | 0.622 | (*175*) |
| $Co_{64}Nb_{8}B_{28}$ | 885 | 0.648 | (*138*) |
| $Co_{63}Nb_{8}B_{29}$ | 888 | 0.643 | (*138*) |
| $Co_{62}Nb_{8}B_{30}$ | 895 | 0.662 | (*138*) |
| $Co_{61}Nb_{8}B_{31}$ | 913 | 0.64 | (*138*) |
| $Co_{60}Nb_{8}B_{32}$ | 923 | 0.645 | (*138*) |
| $Co_{69}W_{17}B_{14}$ | 845 | 0.521 | (*137*) |
| $Co_{66}W_{19}B_{15}$ | 876 | 0.538 | (*137*) |
| $Co_{62}W_{24}B_{14}$ | 886 | 0.54 | (*137*) |
| $Co_{63}W_{21}B_{16}$ | 890 | 0.544 | (*137*) |
| $Co_{59}W_{26}B_{15}$ | 928 | 0.567 | (*137*) |
| $Co_{56}W_{28}B_{16}$ | 942 | 0.576 | (*137*) |
| $Co_{54}W_{27}B_{19}$ | 975 | 0.595 | (*137*) |
| $Co_{63}Mo_{24}B_{13}$ | 856 | 0.546 | (*176*) |

**Continuation of Table S6**

| | | | |
|---|---|---|---|
| $Co_{63}Mo_{20}B_{17}$ | 844 | 0.538 | (*176*) |
| $Co_{64}Mo_{22}B_{14}$ | 834 | 0.532 | (*176*) |
| $Co_{59}Mo_{28}B_{13}$ | 869 | 0.561 | (*176*) |
| $Zr_{71}Ni_{25}Al_{4}$ | 623 | 0.495 | (*177*) |
| $Zr_{67}Ni_{25}Al_{8}$ | 652 | 0.525 | (*177*) |
| $Zr_{64}Ni_{25}Al_{11}$ | 668 | 0.531 | (*177*) |
| $Zr_{60}Ni_{25}Al_{15}$ | 694 | 0.538 | (*177*) |
| $Zr_{56}Ni_{25}Al_{19}$ | 733 | 0.540 | (*177*) |
| $Zr_{51}Ni_{25}Al_{24}$ | 758 | 0.512 | (*177*) |
| $Zr_{65.5}Al_{5.6}Ni_{6.5}Cu_{22.4}$ | 636 | 0.525 | (*178*) |
| $Zr_{65.3}Al_{6.5}Ni_{8.2}Cu_{20}$ | 640 | 0.539 | (*178*) |
| $Zr_{65}Al_{7.5}Ni_{10}Cu_{17.5}$ | 650 | 0.564 | (*178*) |
| $Zr_{64.8}Al_{8.3}Ni_{11.4}Cu_{15.5}$ | 653 | 0.602 | (*178*) |
| $Zr_{64.5}Al_{9.2}Ni_{13.2}Cu_{13.1}$ | 658 | 0.604 | (*178*) |
| $Zr_{63.8}Al_{11.4}Ni_{17.2}Cu_{7.6}$ | 671 | 0.610 | (*178*) |
| $Zr_{53}Co_{23.5}Al_{23.5}$ | 772 | 0.596 | (*179*) |
| $Zr_{53}Co_{22.5}Al_{23.5}Ag_{1}$ | 771 | 0.589 | (*179*) |
| $Zr_{53}Co_{20.5}Al_{23.5}Ag_{3}$ | 773 | 0.596 | (*179*) |
| $Zr_{53}Co_{18.5}Al_{23.5}Ag_{5}$ | 776 | 0.623 | (*179*) |
| $Zr_{53}Co_{16.5}Al_{23.5}Ag_{7}$ | 770 | 0.61 | (*179*) |
| $Zr_{53}Co_{14.5}Al_{23.5}Ag_{9}$ | 769 | 0.608 | (*179*) |
| $Zr_{56}Al_{16}Co_{28}$ | 753 | 0.623 | (*180*) |
| $Zr_{57}Al_{15}Co_{28}$ | 745 | 0.619 | (*180*) |
| $Zr_{58}Al_{14}Co_{28}$ | 732 | 0.607 | (*180*) |
| $Zr_{55}Al_{20}Co_{25}$ | 759 | 0.61 | (*180*) |
| $Zr_{53}Al_{23.5}Ni_{23.5}$ | 771 | 0.599 | (*181*) |
| $Zr_{60}Al_{13.3}Co_{26.7}$ | 718 | 0.573 | (*181*) |
| $Zr_{58.6}Al_{15.4}Co_{26}$ | 724 | 0.565 | (*181*) |
| $Zr_{57.5}Al_{16.9}Co_{25.6}$ | 744 | 0.572 | (*181*) |
| $Zr_{55.8}Al_{19.4}Co_{24.8}$ | 751 | 0.577 | (*181*) |
| $Zr_{54}Al_{22}Co_{24}$ | 768 | 0.584 | (*181*) |
| $Zr_{57.6}Al_{21.2}Co_{21.2}$ | 761 | 0.574 | (*181*) |
| $Zr_{58.6}Al_{15.4}Ni_{26}$ | 707 | 0.555 | (*181*) |
| $Zr_{63}Al_{185}Ni_{18.5}$ | 702 | 0.534 | (*181*) |
| $Zr_{60}Al_{10}Cu_{30}$ | 663 | 0.549 | (*182*) |
| $Zr_{60}Cu_{27.5}Fe_{2.5}Al_{10}$ | 658 | 0.552 | (*182*) |
| $Zr_{60}Cu_{25}Fe_{5}Al_{10}$ | 655 | 0.557 | (*182*) |
| $Zr_{60}Cu_{22.5}Fe_{7.5}Al_{10}$ | 657 | 0.554 | (*182*) |
| $Zr_{60}Cu_{20}Fe_{10Al}l_{10}$ | 670 | 0.559 | (*182*) |
| $Zr_{62.5}Fe_{5}Al_{10}Cu_{22.5}$ | 651 | 0.555 | (*182*) |
| $Zr_{46}Cu_{37.64}Ag_{8.36}Al_{8}$ | 703 | 0.642 | (*183*) |
| $Zr_{46}Cu_{32.64}Ag_{8.36}Al_{8}Be_{5}$ | 707 | 0.6445 | (*183*) |

**Continuation of Table S6**

| | | | |
|---|---|---|---|
| $Zr_{46}Cu_{27.64}Ag_{8.36}Al_8Be_{10}$ | 703 | 0.626 | (*183*) |
| $Zr_{46}Cu_{22.64}Ag_{8.36}Al_8Be_{15}$ | 700 | 0.610 | (*183*) |
| $Zr_{46}Cu_{46}Al_8$ | 715 | 0.615 | (*184*) |
| $Zr_{47}(Cu_{4/5}Ag_{1/5})_{46}Al_7$ | 704 | 0.567 | (*184*) |
| $Zr_{47}(Cu_{4.5/5.5}Ag_{1/5.5})_{46}Al_7$ | 702 | 0.625 | (*184*) |
| $Zr_{47}(Cu_{5/6}Ag_{1/6})_{46}Al_7$ | 703 | 0.625 | (*184*) |
| $Zr_{47}(Cu_{6/7}Ag_{1/7})_{46}Al_7$ | 709 | 0.634 | (*184*) |
| $Zr_{45}(Cu_{4/5}Ag_{1/5})_{48}Al_7$ | 710 | 0.588 | (*184*) |
| $Zr_{45}(Cu_{4.5/5.5}Ag_{1/5.5})_{48}Al_7$ | 711 | 0.616 | (*184*) |
| $Zr_{45}(Cu_{5/6}Ag_{1/6})_{48}Al_7$ | 713 | 0.615 | (*184*) |
| $Zr_{43}(Cu_{5/6}Ag_{1/6})_{50}Al_7$ | 738 | 0.655 | (*184*) |
| $Zr_{50}(Cu_{4/5}Ag_{1/5})_{42}Al_8$ | 703 | 0.609 | (*184*) |
| $Zr_{50}(Cu_{5/6}Ag_{1/6})_{42}Al_8$ | 701 | 0.616 | (*184*) |
| $Zr_{48}(Cu_{3/4}Ag_{1/4})_{44}Al_8$ | 706 | 0.58 | (*184*) |
| $Zr_{48}(Cu_{4/5}Ag_{1/5})_{44}Al_8$ | 707 | 0.625 | (*184*) |
| $Zr_{48}(Cu_{4.5/5.5}Ag_{1/5.5})_{44}Al_8$ | 706 | 0.625 | (*184*) |
| $Zr_{48}(Cu_{5/6}Ag_{1/6})_{44}Al_8$ | 705 | 0.628 | (*184*) |
| $Zr_{48}(Cu_{6/7}Ag_{1/7})_{44}Al_8$ | 706 | 0.626 | (*184*) |
| $Zr_{48}(Cu_{7/8}Ag_{1/8})_{44}Al_8$ | 707 | 0.627 | (*184*) |
| $Zr_{46}(Cu_{4/5}Ag_{1/5})_{46}Al_8$ | 710 | 0.578 | (*184*) |
| $Zr_{46}(Cu_{4.5/5.5}Ag_{1/5.5})_{46}Al_8$ | 703 | 0.624 | (*184*) |
| $Zr_{46}(Cu_{4.5/5.5}Ag_{1/5.5})_{46}Al_8$ | 704 | 0.623 | (*184*) |
| $Zr_{46}(Cu_{5/6}Ag_{1/6})_{46}Al_8$ | 710 | 0.634 | (*184*) |
| $Zr_{53}(Cu_{5/6}Ag_{1/6})_{38}Al_9$ | 711 | 0.63 | (*184*) |
| $Zr_{51}(Cu_{4.5/5.5}Ag_{1/5.5})_{40}Al_9$ | 703 | 0.615 | (*184*) |
| $Zr_{49}(Cu_{5/6}Ag_{1/6})_{42}Al_9$ | 708 | 0.57 | (*184*) |
| $Cu_{60}Zr_{30}Ti_{10}$ | 720 | 0.62 | (*185*) |
| $(Cu_{60}Zr_{30}Ti_{10})_{99}Sn_1$ | 730 | 0.63 | (*185*) |
| $(Cu_{60}Zr_{30}Ti_{10})_{98}Sn_2$ | 730 | 0.63 | (*185*) |
| $(Cu_{60}Zr_{30}Ti_{10)97}Sn_3$ | 747 | 0.65 | (*185*) |
| $(Cu_{60}Zr_{30}Ti_{10})_{96}Sn_4$ | 745 | 0.65 | (*185*) |
| $Cu_{57.5}Hf_{27.5}Ti_{15}$ | 729 | 0.61 | (*186*) |
| $Cu_{57.5}Hf_{25}Ti_{17.5}$ | 722 | 0.60 | (*186*) |
| $Cu_{62.5}Hf_{22.5}Ti_{15}$ | 737 | 0.60 | (*186*) |
| $Cu_{62.5}Hf_{25}Ti_{12.5}$ | 743 | 0.60 | (*186*) |
| $Cu_{60}Hf_{22.5}Ti_{17.5}$ | 723 | 0.61 | (*186*) |
| $Cu_{60}Hf_{27.5}Ti_{12.5}$ | 730 | 0.60 | (*186*) |
| $Cu_{60}Hf_{28.75}Ti_{11.25}$ | 746 | 0.62 | (*186*) |
| $Cu_{50}Zr_{43}Al_7$ | 721 | 0.613 | (*187*) |
| $Cu_{47}Zr_{43}Al_7Ag_3$ | 716 | 0.619 | (*187*) |
| $Cu_{47}Zr_{43}Al_7Be_3$ | 715 | 0.628 | (*187*) |
| $Cu_{43}Zr_{43}Al_7Ag_7$ | 710 | 0.631 | (*187*) |

**Continuation of Table S6**

| | | | |
|---|---|---|---|
| $Cu_{43}Zr_{43}Al_7Be_7$ | 710 | 0.631 | (*187*) |
| $Cu_{53}Hf_{42}Al_5$ | 770 | 0.613 | (*188*) |
| $Cu_{51}Hf_{42}Al_7$ | 776 | 0.622 | (*188*) |
| $Cu_{49}Hf_{42}Al_9$ | 780 | 0.615 | (*188*) |
| $Cu_{47}Hf_{42}Al_{11}$ | 783 | 0.608 | (*188*) |
| $Cu_{54}Hf_{39}Al_7$ | 776 | 0.615 | (*188*) |
| $Cu_{53}Hf_{40}Al_7$ | 777 | 0.623 | (*188*) |
| $Cu_{52}Hf_{41}Al_7$ | 776 | 0.622 | (*188*) |
| $Cu_{50}Hf_{43}Al_7$ | 776 | 0.616 | (*188*) |
| $Cu_{49}Hf_{44}Al_7$ | 773 | 0.601 | (*188*) |
| $Cu_{48}Hf_{45}A_{l7}$ | 773 | 0.579 | (*188*) |
| $Cu_{54.5}Mg_{18.2}Ca_{27.3}$ | 401 | 0.454 | (*189*) |
| $Cu_{50}Mg_{22.7}Ca_{27.3}$ | 392 | 0.454 | (*189*) |
| $Cu_{50}Mg_{18.2}Ca_{31.8}$ | 392 | 0.473 | (*189*) |
| $Cu_{45.5}Mg_{36.4}Ca_{18.1}$ | 391 | 0.459 | (*189*) |
| $Cu_{45.5}Mg_{31.8}Ca_{22.7}$ | 389 | 0.461 | (*189*) |
| $Cu_{45.5}Mg_{27.3}Ca_{27.2}$ | 395 | 0.475 | (*189*) |
| $Cu_{45.5}Mg_{22.7}Ca_{31.8}$ | 388 | 0.489 | (*189*) |
| $Cu_{45.5}Mg_{18.1}Ca_{36.4}$ | 397 | 0.54 | (*189*) |
| $Cu_{40.9}Mg_{36.4}Ca_{22.7}$ | 394 | 0.48 | (*189*) |
| $Cu_{40.9}Mg_{31.8}Ca_{27.3}$ | 392 | 0.499 | (*189*) |
| $Cu_{40.9}Mg_{27.3}Ca_{31.8}$ | 391 | 0.525 | (*189*) |
| $Cu_{40.9}Mg_{22.7}Ca_{36.4}$ | 396 | 0.551 | (*189*) |
| $Cu_{40.9}Mg_{18.2}Ca_{40.9}$ | 393 | 0.548 | (*189*) |
| $Cu_{36.4}Mg_{36.4}Ca_{27.2}$ | 381 | 0.508 | (*189*) |
| $Cu_{36.4}Mg_{31.8}Ca_{31.8}$ | 388 | 0.523 | (*189*) |
| $Cu_{36.4}Mg_{27.2}Ca_{36.4}$ | 383 | 0.542 | (*189*) |
| $Cu_{33.3}Mg_{33.3}Ca_{33.3}$ | 391 | 0.535 | (*189*) |
| $Cu_{55}Hf_{25}Ti_{20}$ | 725 | 0.609 | (*190*) |
| $Cu_{54.9}Hf_{25}Ti_{20}Si_{0.1}$ | 727 | 0.611 | (*190*) |
| $Cu_{54.7}Hf_{25}Ti_{20}Si_{0.3}$ | 731 | 0.610 | (*190*) |
| $Cu_{54.3}Hf_{25}Ti_{20}Si_{0.7}$ | 736 | 0.618 | (*190*) |
| $Cu_{54}Hf_{25}Ti_{20}Si_1$ | 745 | 0.618 | (*190*) |
| $Cu_{54.9}Hf_{25}Ti_{20}Y_{0.1}$ | 725 | 0.609 | (*190*) |
| $Cu_{54.7}Hf_{25}Ti_{20}Y_{0.3}$ | 725 | 0.609 | (*190*) |
| $Cu_{54.3}Hf_{25}Ti_{20}Y_{0.7}$ | 725 | 0.612 | (*190*) |
| $Cu_{54}Hf_{25}Ti_{20}Y_1$ | 725 | 0.612 | (*190*) |
| $Cu_{65}Hf_{35}$ | 787 | 0.62 | (*191*) |
| $Cu_{50}Zr_{48}Hf_2$ | 676 | 0.539 | (*192*) |
| $Cu_{50}Zr_{45}Hf_5$ | 680 | 0.546 | (*192*) |
| $Cu_{50}Zr_{40}Hf_{10}$ | 690 | 0.554 | (*192*) |
| $Cu_{50}Zr_{30}Hf_{20}$ | 707 | 0.510 | (*192*) |

**Continuation of Table S6**

| | | | |
|---|---|---|---|
| $Mg_{66}Zn_{30}Ca_{3}Sr_{1}$ | 357 | 0.549 | (*193*) |
| $Mg_{66}Zn_{29}Ca_{3}Sr_{1}Ga_{1}$ | 418 | 0.535 | (*193*) |
| $Mg_{66}Zn_{28}Ca_{3}Sr_{1}Ga_{2}$ | 406 | 0.532 | (*193*) |
| $Mg_{66}Zn_{27}Ca_{3}Sr_{1}Ga_{3}$ | 422 | 0.529 | (*193*) |
| $Mg_{66}Zn_{26}Ca_{3}Sr_{1}Ga_{4}$ | 413 | 0.530 | (*193*) |
| $Mg_{66}Zn_{25}Ca_{3}Sr_{1}Ga_{5}$ | 423 | 0.526 | (*193*) |
| $Mg_{66}Zn_{24}Ca_{3}Sr_{1}Ga_{6}$ | 417 | 0.520 | (*193*) |
| $Mg_{58}Cu_{27}Zn_{5}Y_{10}$ | 427 | 0.567 | (*127*) |
| $Mg_{58}Cu_{25}Zn_{7}Y_{10}$ | 433 | 0.576 | (*127*) |
| $Mg_{70}Cu_{15}Zn_{5}Y_{10}$ | 411 | 0.55 | (*127*) |
| $Mg_{75}Cu_{14.5}Zn_{3.5}Y_{7}$ | 402 | 0.543 | (*127*) |
| $Mg_{66}Zn_{30}Ca_{4}$ | 367 | 0.56 | (*126*) |
| $Mg_{66}Zn_{30}Ca_{3.5}Sr_{0.5}$ | 369 | 0.571 | (*126*) |
| $Mg_{66}Zn_{30}Ca_{3}Sr_{1}$ | 369 | 0.564 | (*126*) |
| $Mg_{66}Zn_{30}Ca_{2.5}Sr_{1.5}$ | 369 | 0.555 | (*126*) |
| $Mg_{58}Cu_{30.5}Y_{11.5}$ | 424 | 0.557 | (*194*) |
| $Mg_{58.5}Cu_{30.5}Y_{11}$ | 422 | 0.554 | (*194*) |
| $Mg_{65}Cu_{25}Y_{10}$ | 417 | 0.566 | (*194*) |
| $Mg_{65}Cu_{7.5}Ni_{7.5}Ag_{5}Zn_{5}Gd_{10}$ | 440 | 0.606 | (*195*) |
| $Mg_{65}Cu_{7.5}Ni_{7.5}Ag_{5}Zn_{5}Gd_{7.5}Y_{2.5}$ | 438 | 0.609 | (*195*) |
| $Mg_{65}Cu_{7.5}Ni_{7.5}Ag_{5}Zn_{5}Gd_{5}Y_{5}$ | 434 | 0.604 | (*195*) |
| $Mg_{65}Cu_{7.5}Ni_{7.5}Ag_{5}Zn_{5}Gd_{2.5}Y_{7.5}$ | 433 | 0.589 | (*195*) |
| $Mg_{65}Cu_{7.5}Ni_{7.5}Ag_{5}Zn_{5}Y_{10}$ | 430 | 0.591 | (*195*) |
| $Au_{40}Cu_{35.5}Ag_{7.5}Si_{17}$ | 417 | 0.584 | (*124*) |
| $Au_{45}Cu_{30.5}Ag_{7.5}Si_{17}$ | 399 | 0.591 | (*124*) |
| $Au_{50}Cu_{25.5}Ag_{7.5}Si_{17}$ | 377 | 0.578 | (*124*) |
| $Au_{55}Cu_{20.5}Ag_{7.5}Si_{17}$ | 371 | 0.661 | (*124*) |
| $Au_{60}Cu_{15.5}Ag_{7.5}Si_{17}$ | 359 | 0.536 | (*124*) |
| $Au_{70}Cu_{5.5}Ag_{7.5}Si_{17}$ | 339 | 0.499 | (*124*) |
| $Au_{65}Cu_{10.5}Ag_{7.5}Si_{17}$ | 342 | 0.504 | (*124*) |
| $Au_{60}Cu_{15.5}Ag_{7.5}Si_{17}$ | 359 | 0.536 | (*124*) |
| $Au_{50}Cu_{25.5}Ag_{7.5}Si_{17}$ | 377 | 0.578 | (*124*) |
| $Au_{49}Ag_{5.5}Pd_{2.3}Cu_{26.9}Si_{16.3}$ | 401 | 0.623 | (*96*) |
| $Au_{52}Pd_{2.3}Cu_{29.2}Si_{16.5}$ | 393 | 0.604 | (*96*) |
| $Au_{46}Ag_{5}Cu_{29}Si_{20}$ | 395 | 0.595 | (*96*) |
| $Al_{40}La_{35}Y_{10}Ni_{15}$ | 586 | 0.536 | (*196*) |
| $Al_{35}La_{33}Gd_{17}Ni_{10}Co_{5}$ | 560 | 0.523 | (*196*) |
| $Al_{35}La_{30}Ce_{20}Ni_{15}$ | 542 | 0.501 | (*196*) |
| $Al_{35}Gd_{33}Er_{17}Co_{15}$ | 586 | 0.48 | (*196*) |
| $Pt_{57.5}Cu_{14.7}Ni_{5.3}P_{22.5}$ | 508 | 0.639 | (*197*) |
| $Pt_{42.5}Cu_{27}Ni_{9.5}P_{21}$ | 515 | 0.59 | (*197*) |
| $Pt_{60}Cu_{16}Co_{2}P_{22}$ | 506 | 0.574 | (*197*) |

**Continuation of Table S6**

| | | | |
|---|---|---|---|
| $Zn_{40}Mg_{11}Ca_{31}Yb_{18}$ | 396 | 0.594 | (*130*) |
| $Zn_{40}Mg_{11}Ca_{35}Yb_{14}$ | 393 | 0.597 | (*130*) |
| $Pr_{65}Cu_{20}Ni_{10}Al_{5}$ | 390 | 0.542 | (*198*) |
| $Pr_{55}Cu_{23}Ni_{12}Al_{10}$ | 428 | 0.590 | (*198*) |
| $Pr_{60}Cu_{20}Ni_{10}Al_{10}$ | 417 | 0.575 | (*198*) |
| $Pr_{65}Cu_{17}Ni_{8}Al_{10}$ | 402 | 0.553 | (*198*) |
| $Pr_{55}Cu_{20}Ni_{10}Al_{15}$ | 445 | 0.605 | (*198*) |
| $Pr_{60}Cu_{17}Ni_{8}Al_{15}$ | 424 | 0.562 | (*198*) |
| $Pr_{65}Cu_{13}Ni_{7}Al_{15}$ | 421 | 0.560 | (*198*) |
| $Pr_{55}Cu_{17}Ni_{8}Al_{20}$ | 458 | 0.582 | (*198*) |
| $Pr_{60}Cu_{13.3}Ni_{6.7}Al_{20}$ | 446 | 0.567 | (*198*) |
| $Pr_{55}Cu_{13.3}Ni_{6.7}Al_{25}$ | 473 | 0.600 | (*198*) |
| $Pr_{50}Cu_{13.3}Ni_{6.7}Al_{30}$ | 509 | 0.621 | (*198*) |
| $Pr_{55}Cu_{10}Ni_{5}Al_{30}$ | 498 | 0.606 | (*198*) |
| $Y_{55}Al_{25}Co_{20}$ | 633 | 0.597 | (*199*) |
| $La_{55}Al_{25}Co_{20}$ | 477 | 0.619 | (*199*) |
| $Pr_{55}Al_{25}Co_{20}$ | 509 | 0.616 | (*199*) |
| $Nd_{55}Al_{25}Co_{22}$ | 525 | 0.611 | (*199*) |
| $Sm_{55}Al_{25}Co_{20}$ | 529 | 0.598 | (*199*) |
| $Gd_{55}Al_{25}Co_{20}$ | 585 | 0.602 | (*199*) |
| $Tb_{55}Al_{25}Co_{20}$ | 612 | 0.611 | (*199*) |
| $Dy_{55}Al_{25}Co_{20}$ | 635 | 0.616 | (*199*) |
| $Ho_{55}Al_{25}Co_{20}$ | 649 | 0.615 | (*199*) |
| $Er_{55}Al_{25}Co_{20}$ | 663 | 0.628 | (*199*) |
| $Gd_{56}Al_{24}Co_{20}$ | 576 | 0.60 | (*200*) |
| $Gd_{36}Y_{20}Al_{24}Co_{20}$ | 603 | 0.60 | (*200*) |
| $Gd_{40}Y_{16}Al_{24}Co_{20}$ | 598 | 0.62 | (*200*) |
| $Gd_{50}Y_{6}Al_{24}Co_{20}$ | 587 | 0.61 | (*200*) |
| $Gd_{36}Nd_{20}Al_{24}Co_{20}$ | 557 | 0.63 | (*200*) |
| $La_{60}Cu_{20}Ni_{10}Al_{10}$ | 387 | 0.56 | (*200*) |
| $Ce_{60}Cu_{20}Ni_{10}Al_{10}$ | 374 | 0.58 | (*200*) |
| $Pr_{60}Cu_{20}Ni_{10}Al_{10}$ | 417 | 0.59 | (*200*) |
| $Nd_{60}Cu_{20}Ni_{10}Al_{10}$ | 438 | 0.60 | (*200*) |
| $Tm_{39}Y_{16}Al_{25}Co_{20}$ | 664 | 0.609 | (*90*) |
| $Tm_{55}Al_{25}Co_{20}$ | 678 | 0.575 | (*90*) |
| $Tm_{45}Y_{10}Al_{25}Co_{20}$ | 672 | 0.614 | (*90*) |
| $Tm_{27.5}Y_{27.5}Al_{25}Co_{20}$ | 664 | 0.616 | (*90*) |
| $Tm_{40}Zr_{15}Al_{25}Co_{20}$ | 704 | 0.625 | (*90*) |
| $Tm_{40}Y_{15}Al_{25}Co_{10}Ni_{10}$ | 668 | 0.619 | (*90*) |
| $(Gd_{0.8}Sc_{0.2})_{60}Al_{15}(Co_{0.8}Ni_{0.2})_{25}$ | 588 | 0.56 | (*201*) |
| $(Gd_{0.7}Sc_{0.3})_{60}Al_{15}(Co_{0.7}Ni_{0.3})_{25}$ | 593 | 0.556 | (*201*) |
| $(Gd_{0.6}Sc_{0.4})_{60}Al_{15}(Co_{0.6}Ni_{0.4})_{25}$ | 599 | 0.602 | (*201*) |

**Continuation of Table S6**

| | | | |
|---|---|---|---|
| $(Gd_{0.5}Sc_{0.5})_{60}Al_{15}(Co_{0.5}Ni_{0.5})_{25}$ | 583 | 0.579 | (*201*) |
| $(Gd_{0.6}Sc_{0.4})_{65}Al_{10}(Co_{0.6}Ni_{0.4})_{25}$ | 567 | 0.564 | (*201*) |
| $(Gd_{0.6}Sc_{0.4})_{55}Al_{20}(Co_{0.6}Ni_{0.4})_{25}$ | 622 | 0.607 | (*201*) |
| $Gd_{0.6}Sc_{0.4})_{60}Al_{15}(Co_{0.6}Ni_{0.4})_{25}$ | 574 | 0.565 | (*201*) |
| $(Gd_{2/3}Sc_{1/3})_{60}Al_{20}Co_{20}$ | 601 | 0.651 | (*201*) |
| $La_{62}Al_{14}Cu_{20}Ag_{4}$ | 404 | 0.554 | (*202*) |
| $La_{62}Al_{14}(Cu_{5/6}Ag_{1/6})_{20}(Ni_{1/2}Co_{1/2})_{4}$ | 412 | 0.578 | (*202*) |
| $La_{62}Al_{14}(Cu_{5/6}Ag_{1/6})_{16}(Ni_{1/2}Co_{1/2})_{8}$ | 415 | 0.586 | (*202*) |
| $La_{62}Al_{14}(Cu_{5/6}Ag_{1/6})_{14}(Ni_{1/2}Co_{1/2})_{10}$ | 422 | 0.580 | (*202*) |
| $La_{62}Al_{14}(Cu_{5/6}Ag_{1/6})_{12}(Ni_{1/2}Co_{1/2})_{12}$ | 429 | 0.615 | (*202*) |
| $La_{60}Al_{14}(Cu_{5/6}Ag_{1/6})_{16}(Ni_{1/2}Co_{1/2})_{10}$ | 426 | 0.573 | (*202*) |
| $La_{62}Al_{14}(Cu_{5/6}Ag_{1/6})_{14}(Ni_{1/2}Co_{1/2})_{10}$ | 422 | 0.580 | (*202*) |
| $La_{64}Al_{14}(Cu_{5/6}Ag_{1/6})_{12}(Ni_{1/2}Co_{1/2})_{10}$ | 421 | 0.613 | (*202*) |
| $La_{65}Al_{14}(Cu_{5/6}Ag_{1/6})_{11}(Ni_{1/2}Co_{1/2})_{10}$ | 419 | 0.610 | (*202*) |
| $La_{66}Al_{14}(Cu_{5/6}Ag_{1/6})_{10}(Ni_{1/2}Co_{1/2})_{10}$ | 415 | 0.601 | (*202*) |
| $La_{68}Al_{14}(Cu_{5/6}Ag_{1/6})_{8}(Ni_{1/2}Co_{1/2})_{10}$ | 415 | 0.582 | (*202*) |
| $Dy_{40}Y_{16}Al_{24}Co_{20}$ | 633 | 0.626 | (*74*) |
| $Dy_{46}Y_{10}Al_{24}Co_{20}$ | 631 | 0.628 | (*74*) |
| $Dy_{46}Y_{10}Al_{24}Co_{18}Fe_{2}$ | 627 | 0.633 | (*74*) |
| $Dy_{46}Y_{10}Al_{23}Co_{20}Nb_{1}$ | 622 | 0.621 | (*74*) |
| $Er_{36}Al_{24}Co_{20}Y_{20}$ | 661 | 0.617 | (*77*) |
| $Er_{46}Al_{24}Co_{20}Y_{10}$ | 653 | 0.609 | (*77*) |
| $Er_{50}Al_{24}Co_{20}Y_{6}$ | 651 | 0.603 | (*77*) |
| $Ce_{68}Al_{10}Cu_{20}Fe_{2}$ | 352 | 0.497 | (*77*) |
| $Nd_{60}Al_{15}Ni_{10}Cu_{10}Fe_{5}$ | 430 | 0.55 | (*79*) |
| $Nd_{60}Al_{15}Ni_{10}Cu_{10}Co_{5}$ | 463 | 0.59 | (*79*) |
| $Nd_{61}Al_{11}Ni_{8}Co_{5}Cu_{15}$ | 445 | 0.60 | (*79*) |
| $Nd_{60}Al_{15}Co_{10}Cu_{10}Fe_{5}$ | 457 | 0.59 | (*79*) |
| $Ho_{39}Al_{24}Co_{20}Y_{12}Zr_{5}$ | 656 | 0.62 | (*82*) |
| $Ho_{39}Al_{25}Co_{20}Y_{16}$ | 649 | 0.61 | (*82*) |
| $Ce_{60}Al_{10}Ni_{10}Cu_{20}$ | 373 | 0.57 | (*203*) |
| $Ce_{70}Al_{10}Ni_{10}Cu_{10}$ | 359 | 0.56 | (*203*) |
| $Ce_{65}Al_{12.5}Ni_{12.5}Cu_{10}$ | 371 | 0.58 | (*203*) |
| $Ce_{60}Al_{15}Ni_{15}Cu_{10}$ | 390 | 0.61 | (*203*) |
| $Ce_{65}Al_{10}Ni_{10}Cu_{10}Nb_{5}$ | 359 | 0.56 | (*203*) |
| $Ce_{57}Al_{10}Ni_{12.5}Cu_{15.5}Nb_{5}$ | 369 | 0.58 | (*203*) |
| $La_{57.5}Al_{32.5}C_{10}$ | 577 | 0.60 | (*204*) |
| $La_{60}Al_{30}C_{10}$ | 562 | 0.59 | (*204*) |
| $La_{62.5}Al_{27.5}C_{10}$ | 556 | 0.57 | (*204*) |
| $La_{65}Al_{25}C_{10}$ | 526 | 0.55 | (*204*) |
| $La_{67.5}Al_{22.5}C_{10}$ | 507 | 0.56 | (*204*) |

**Table S7.** Thermodynamic and kinetic parameters of the W-Co-Ta-B BMGs. $\Delta H_f$ is melting enthalpy; $\Delta S_f$ is melting entropy; $\Delta G(T_g)$ is the excess Gibbs free energy of the supercooled liquid at the glass transition temperature; $m$ is the value of liquid fragility.

| Composition | Name | $\Delta H_f$/kJ·mol$^{-1}$ | $\Delta S_f$/J·mol$^{-1}$. K$^{-1}$ | $\Delta G(T_g)$/kJ·mol$^{-1}$ | $m$ |
| --- | --- | --- | --- | --- | --- |
| $W_{46}Co_{31}Ta_5B_{18}$ | W46 | 1.556 | 0.85 | 0.538 | 50 |
| $W_{44}Co_{33}Ta_5B_{18}$ | W44 | 1.797 | 0.98 | 0.633 | 49 |
| $W_{42}Co_{35}Ta_5B_{18}$ | W42 | 1.879 | 1.03 | 0.679 | 41 |
| $W_{40}Co_{37}Ta_5B_{18}$ | W40 | 2.023 | 1.11 | 0.736 | 52 |
| $W_{38}Co_{41}Ta_5B_{16}$ | W38 | 3.129 | 1.71 | 1.246 | 25 |
| $W_{34.5}Co_{46}Ta_5B_{14.5}$ | W34.5 | 2.442 | 1.33 | 1.011 | 36 |

**Table S8.** Comparison of crystallization activation energy and crystallization temperature ($T_x$) of different BMGs.

| Composition | $T_x$ (K) | Activation energy (kJ/mol) | Ref. |
| --- | --- | --- | --- |
| $W_{44}Co_{33}Ta_5B_{18}$ | 1236 | 964.4 | This work |
| $Re_{26.8}Co_{44.1}Ta_{7.0}B_{22.1}$ | 1108 | 560 | (*8*) |
| $Re_{31}Co_{32}Ta_{11}B_{26}$ | 1189 | 732 | (*8*) |
| $Ir_{35}Ni_{25}Ta_{40}$ | 1235 | 485 | (*57*) |
| $Ir_{35}Ni_{20}Ta_{40}B_5$ | 1222 | 623 | (*57*) |
| $Co_{61}Ta_6B_{33}$ | 962 | 867 | (*205*) |
| $Co_{59}Ta_8B_{33}$ | 986 | 780 | (*205*) |
| $Co_{57}Ta_{10}B_{33}$ | 1006 | 707 | (*205*) |
| $Co_{53}Ta_{10}B_{37}$ | 1032 | 914 | (*205*) |
| $Fe_{72}Al_5Ga_2P_{11}C_6B_4$ | 801 | 405 | (*206*) |
| $Fe_{70}Nb_2Al_5Ga_2P_{11}C_6B_4$ | 792 | 422 | (*206*) |
| $Ni_{60}Pd_{20}P_{14}Si_2B_4$ | 706 | 278 | (*154*) |
| $Ni_{60}Pd_{20}P_{20}$ | 667 | 199 | (*154*) |
| $Cu_{50}Zr_{50}$ | 714 | 435 | (*207*) |
| $Cu_{49}Zr_{49}Ag_2$ | 721 | 389 | (*207*) |
| $Cu_{47}Zr_{47}Ag_6$ | 729 | 368 | (*207*) |
| $Cu_{45}Zr_{45}Ag_{10}$ | 737 | 348 | (*207*) |
| $Zr_{56}Co_{24}Al_{20}$ | 818 | 267 | (*208*) |
| $Zr_{55}Al_{10}Ni_5Cu_{30}$ | 788 | 269.9 | (*209*) |
| $Zr_{56}Co_{24}Ag_4Al_{16}$ | 767 | 327 | (*210*) |
| $Zr_{56}Co_{28}Al_{16}$ | 765 | 301 | (*210*) |
| $Zr_{65}Ni_{10}Cu_{17.5}Al_{7.5}$ | 712 | 309 | (*211*) |
| $Zr_{52.5}Ni_{14.6}Cu_{17.9}Al_{10}Ti_5$ | 743 | 333 | (*211*) |
| $Zr_{55.5}Cu_{23.25}Ni_9Al_{12.25}$ | 773 | 314.9 | (*212*) |
| $Zr_{57.32}Cu_{22.32}Ni_{10.56}Al_{9.8}$ | 758 | 420.6 | (*212*) |
| $Zr_{58.08}Cu_{21.08}Ni1_{1.04}Al_{9.8}$ | 757 | 436.4 | (*212*) |
| $Zr_{6.25}Cu_{15.5}Ni_{12}Al_{12.25}$ | 770 | 230.5 | (*212*) |
| $Ti_{41}Zr_{25}Be_{28}Fe_6$ | 723 | 179 | (*213*) |
| $Ti_{41}Zr_{25}Be_{28}V_6$ | 632 | 212 | (*213*) |
| $Ti_{41}Zr_{25}Be_{28}Ni_6$ | 679 | 136 | (*213*) |
| $Ti_{41}Zr_{25}Be_{28}Ag_6$ | 657 | 242 | (*213*) |
| $Ti_{41}Zr_{25}Be_{28}Al_6$ | 694 | 222.5 | (*213*) |
| $Ti_{41}Zr_{25}Be_{28}Ag_6$ | 656 | 242.5 | (*213*) |
| $Ti_{41}Zr_{25}Be_{28}Cu_6$ | 671 | 185.7 | (*213*) |
| $Ti_{41}Zr_{25}Be_{28}Cr_6$ | 676 | 200 | (*213*) |
| $Er_{36}Ho_{20}Al_{24}Co_{20}$ | 705 | 277 | (*214*) |
| $Dy_{46}Y_{10}Al_{24}Co_{20}$ | 675 | 255 | (*215*) |
| $Nd_{60}Co_{20}Al_{20}$ | 545 | 122 | (*216*) |
| $Y_{56}Al_{24}Co_{20}$ | 690 | 267 | (*217*) |
| $Y_{46}Zr_{10}Al_{24}Co_{20}$ | 724 | 319 | (*217*) |

**Continuation of Table S8**

| | | | |
| --- | --- | --- | --- |
| $Ce_{60}Al_{10}Ni_{10}Cu_{20}$ | 426 | 128.3 | (*218*) |
| $La_{55}Al_{25}Ni_{5}Cu_{10}Co_{5}$ | 516 | 131 | (*219*) |
| $Nd_{60}Al_{10}Co_{30}$ | 520 | 236.1 | (*209*) |
| $Gd_{53}Al_{24}Co_{20}Zr_{3}$ | 670 | 244 | (*209*) |
| $Sm_{55}Al_{25}Co_{20}$ | 625 | 297.2 | (*220*) |
| $Gd_{55}Al_{25}Co_{20}$ | 655 | 356.6 | (*221*) |
| $Pd_{40}Cu_{30}Ni_{10}P_{20}$ | 670 | 236 | (*222*) |
| $Au_{49}Ag_{5.5}Pd_{2.3}Cu_{26.9}Si_{16.3}$ | 453 | 133 | (*223, 224*) |
| $Al_{40}La_{35}Y_{10}Ni_{15}$ | 627 | 306 | (*196*) |
| $Ca_{65}Mg_{15}Zn_{20}$ | 408 | 116 | (*225*) |
| Vit 1 | 710 | 192.56 | (*226*) |
| $Mg_{60}Cu_{30}Y_{10}$ | 466 | 125.4 | (*227*) |
| $(Mg_{0.98}Al_{0.02})_{60}Cu_{30}Y_{10}$ | 454 | 164 | (*227*) |
| $(Mg_{0.96}Al_{0.04})_{60}Cu_{30}Y_{10}$ | 455 | 164 | (*227*) |